\documentclass[twocolumn]{aastex701}

\usepackage{CJKutf8}
\usepackage{xcolor}
\usepackage{amsmath}
\usepackage{longtable}

\definecolor{RoyalBlue}{RGB}{65,105,225}
\newcommand{\cnname}[1]{%
  \begin{CJK*}{UTF8}{gbsn}#1\end{CJK*}%
}

\shortauthors{Li et al.}

\begin{document}

\title{The Rarity of Accreting Protoplanets in the Full VLT/MUSE H$\alpha$ Census}

\author[0009-0004-7187-0115]{Zhuhai Li (\cnname{李竹海})}
\affiliation{Department of Astronomy, School of Physics, Peking University, Beijing 100871, China}
\affiliation{Kavli Institute for Astronomy and Astrophysics, Peking University, Beijing 100871, China}
\email[show]{zhuhaili@stu.pku.edu.cn}

\author[0000-0001-9290-7846]{Ruobing Dong (\cnname{董若冰})}
\affiliation{Kavli Institute for Astronomy and Astrophysics, Peking University, Beijing 100871, China}
\affiliation{Department of Physics \& Astronomy, University of Victoria, Victoria, BC V8P 5C2, Canada}
\email[show]{rbdong@pku.edu.cn}

\author[0000-0002-3053-3575]{Jun Hashimoto}
\affiliation{Academia Sinica Institute of Astronomy \& Astrophysics (ASIAA), 11F of Astronomy-Mathematics Building, AS/NTU, No.1, Sec. 4, Roosevelt Rd., Taipei 106319, Taiwan}
\affiliation{Astrobiology Center, National Institutes of Natural Sciences, 2-21-1 Osawa, Mitaka, Tokyo 181-8588, Japan}
\email{hashmtjn542@yahoo.co.jp}

\author[0000-0002-6318-0104]{Chen Xie (\cnname{谢晨})}
\affiliation{William H. Miller III Department of Physics and Astronomy, Johns Hopkins University, 3400 N. Charles Street, Baltimore, MD 21218, USA}
\email{cxie21@jh.edu}

\author[0000-0003-2948-5614]{Haochang Jiang (\cnname{蒋昊昌})}
\affiliation{Max-Planck Institute for Astronomy (MPIA), Königstuhl 17, 69117 Heidelberg, Germany}
\email{h-jiang@mpia.de}

\author[0000-0002-7695-7605]{Myriam Benisty}
\affiliation{Max-Planck Institute for Astronomy (MPIA), Königstuhl 17, 69117 Heidelberg, Germany}
\email{benisty@mpia.de}

\author[0000-0001-7668-8022]{H\'ector C\'anovas}
\affiliation{Telespazio UK S.L. for European Space Agency (ESA), European Space Astronomy Centre (ESAC), Camino Bajo del Castillo s/n, 28692 Villanueva de la Ca\~{n}ada, Madrid, Spain}
\email{Hector.Canovas@ext.esa.int}

\author[0000-0003-0568-9225]{Yuhiko Aoyama}
\affiliation{School of Physics and Astronomy, Sun Yat-sen University, Guangdong 519082, China}
\email{aoyama@sysu.edu.cn}

\author[0000-0002-6617-3823]{Claudio Caceres}
\affiliation{Instituto de Astrof\'isica, Departamento de F\'isica y Astronom\'ia, Facultad de Ciencias Exactas, Universidad Andres Bello, Av. Fern\'andez Concha 700, Santiago, Chile}
\email{claudio.caceres@unab.cl}

\author[0000-0001-8627-0404]{Julien H. Girard}
\affiliation{Space Telescope Science Institute, 3700 San Martin Drive, Baltimore, MD 21218, USA}
\email{jgirard@stsci.edu}

\author[0000-0001-5130-9153]{Sebastiaan Y. Haffert}
\affiliation{Leiden Observatory, Leiden University, PO Box 9513, 2300 RA Leiden, The Netherlands}
\affiliation{Center for Astronomical Adaptive Optics, Department of Astronomy, University of Arizona, 933 N. Cherry Avenue, Tucson, AZ 85718, USA}
\email{haffert@strw.leidenuniv.nl}

\author[0000-0002-9017-3663]{Yasuhiro Hasegawa}
\affiliation{Jet Propulsion Laboratory, California Institute of Technology, Pasadena, CA 91109, USA}
\email{yasuhiro.hasegawa@jpl.nasa.gov}

\author{Takayuki Muto}
\affiliation{Division of Liberal Arts, Kogakuin University, 1-24-2, Nishi-Shinjuku, Shinjuku-ku, Tokyo 163-8677, Japan}
\email{muto@cc.kogakuin.ac.jp}

\author{Ricardo Ramirez}
\affiliation{Instituto de Astrof\'isica, Departamento de F\'isica y Astronom\'ia, Facultad de Ciencias Exactas, Universidad Andres Bello, Av. Fern\'andez Concha 700, Santiago, Chile}
\email{ricardolramirezreyes@gmail.com}

\author{Soumyadeep C. Sarkar}
\affiliation{Instituto de Astrof\'isica, Departamento de F\'isica y Astronom\'ia, Facultad de Ciencias Exactas, Universidad Andres Bello, Av. Fern\'andez Concha 700, Santiago, Chile}
\email{s.csarkar@uandresbello.edu}

\author[0000-0002-6510-0681]{Motohide Tamura}
\affiliation{Department of Astronomy, Graduate School of Science, The University of Tokyo, 7-3-1 Hongo, Bunkyo-ku, Tokyo 113-0003, Japan}
\affiliation{Astrobiology Center, Mitaka, Tokyo 181-8588, Japan}
\email{motohide.tamura@abc-nins.jp}

\author[0000-0002-4309-6343]{Kevin Wagner}
\affiliation{Center for Astronomical Adaptive Optics, Department of Astronomy, University of Arizona, 933 N. Cherry Avenue, Tucson, AZ 85718, USA}
\email{kevinwagner@arizona.edu}



\begin{abstract}

Accreting protoplanets embedded in protoplanetary disks provide a direct view of ongoing planet formation. Yet confirmed examples remain rare, and their occurrence rate is poorly constrained. Here we present a systematic VLT/MUSE H$\alpha$ search for accreting protoplanets in 60 protoplanetary disks, the largest survey of this kind to date. Over 85\% of the targets show resolved millimeter-continuum substructures. Using a uniform reduction and sensitivity-estimation framework, we recover all previously reported companions in the usable field of view, identify a new H$\alpha$ companion candidate around HD~34282, and derive $5\sigma$ H$\alpha$ line-luminosity limits for all targets. We use three known H$\alpha$-emitting protoplanets, PDS~70~b, PDS~70~c, and WISPIT~2b, as empirical benchmarks for interpreting these limits. 
Twenty observations are sensitive to planets no fainter in H$\alpha$ than WISPIT~2b throughout projected separations of 40--100\,au. No such planet is detected in this sensitivity-selected subsample, yielding a one-sided 95\% upper limit of 14\% on the fraction of disks hosting at least one such planet. By contrast, only six and two observations reach the H$\alpha$ luminosities of PDS~70~b and c, respectively, throughout the same interval, leaving the occurrence of these fainter accreting planets poorly constrained. For a fiducial PDS~70~c-like planet, our H$\alpha$ limits also imply typical planet-to-star accretion-rate ratio upper limits of $\lesssim0.01$, assuming negligible local extinction and the adopted H$\alpha$--accretion relations. These results provide a statistical benchmark for the occurrence and growth of H$\alpha$-bright giant planets, while highlighting the limited sensitivity to fainter accretors.


\end{abstract}

\keywords{\uat{Protoplanetary disks}{1300} --- \uat{Exoplanets}{498} --- \uat{Exoplanet formation}{492} --- \uat{Direct imaging}{387} --- \uat{Spectroscopy}{1558} --- \uat{Accretion}{14}}


\section{Introduction} 
\label{sec:intro}
\setcounter{footnote}{0}

Planets are ubiquitous and remarkably diverse in our galaxy \citep{2021ARA&A..59..291Z}, yet the physical pathways by which they form remain uncertain. Directly identifying planets that are still forming in protoplanetary disks is therefore essential, because such planets provide the most direct constraints on where planets emerge, how they accrete, and how local disk environments shape their growth.

Substantial effort has been devoted to finding young planets embedded in protoplanetary disks, partly motivated by spatially resolved observations that reveal a wide variety of disk substructures, including spirals, rings, and gaps \citep[e.g.,][]{2012ApJ...748L..22M,2018A&A...620A..94G,2018ApJ...869...17L,2018ApJ...869L..41A,2020ApJ...892..111F,2023ASPC..534..605B}. Many of these features are commonly interpreted as potential signatures of planet--disk interactions \citep{2015ApJ...809L...5D,2015ApJ...809...93D}.
Most searches for such embedded planets have targeted infrared emission from planetary photospheres or circumplanetary disks (CPDs) \citep[e.g.,][]{2023A&A...669A.145C,Asensio2021,2024ApJ...972...25S,2021A&A...648A..92P}. This approach has led to several detections of planets and planet candidates, such as PDS~70~b and c \citep{2018A&A...617A..44K,2020AJ....159..263W,2021AJ....161..148W}, WISPIT~2b and 2c \citep{2025ApJ...990L...9C,2025ApJ...990L...8V,Lawlor_2026}, and AB Aur~b \citep{2022NatAs...6..751C}. Nevertheless, given the scale of infrared high-contrast imaging surveys of young disks, the overall detection yield remains remarkably low. 
Searches for CPDs in millimeter dust emission have also been pursued, motivated in part by the compact continuum emission associated with PDS~70~c \citep{2021ApJ...916L...2B,2019ApJ...879L..25I}. These observations probe cold dust in CPDs, but detections remain rare
\citep{2021ApJ...916...51A}.

In order to grow, a planet must accrete material from its birth environment. A promising way to catch planets while they are actively growing is thus to search for accretion line emission. Gas accreting onto a young giant planet can produce shocks hot enough to generate hydrogen emission \citep{2018ApJ...866...84A,2021ApJ...917L..30A,chen2026thermodynamicsviscouslyheatedcircumplanetary}. This process is analogous to accretion onto young stars \citep{2016ARA&A..54..135H}, but occurs in a different physical regime because planetary objects have lower masses and potentially different magnetic-field geometries \citep{2019ApJ...885...94T,2015ApJ...799...16Z}. Among accretion tracers, H$\alpha$ is especially attractive because it is expected to be the brightest observable line associated with planetary accretion and, in favorable systems, can provide higher companion-to-star contrast than infrared emission \citep{2014ApJ...781L..30C,2014ApJ...783L..17Z}. This approach has already delivered landmark detections of H$\alpha$ emission from planets such as PDS~70~b and c \citep{2019NatAs...3..749H,2020AJ....159..222H,2021AJ....161..244Z,2025AJ....169...35C} and WISPIT~2b \citep{2025ApJ...990L...9C}. 

So far, several H$\alpha$ surveys have targeted young disks in search of accreting planets \citep{2019A&A...622A.156C,2020A&A...644A.149X,2020A&A...633A.119Z,2022A&A...668A.138H,2023AJ....165..225F}. The vast majority have yielded non-detections. These null results are difficult to interpret for two reasons. First, although recent work has demonstrated how survey sensitivities and non-detections can constrain occurrence rates, the modest sizes of individual surveys still lead to broad statistical uncertainties \citep[e.g.,][]{2025AJ....169..262P}.
Second, existing searches differ widely in instruments, observing modes, and reduction methods. They include narrowband high-contrast imaging instruments such as Magellan/MagAO \citep{2023AJ....165..225F}, Subaru/SCExAO+VAMPIRES \citep{2020JATIS...6d5004U,2024AJ....167..105H}, HST/WFC3 \citep[e.g.,][]{2021AJ....161..244Z}, and VLT/SPHERE/ZIMPOL \citep[e.g.,][]{2019A&A...622A.156C}, as well as integral-field spectroscopy with the Multi
Unit Spectroscopic Explorer on the VLT (VLT/MUSE) \citep{2020A&A...644A.149X}. These observations also use different post-processing strategies, including Angular and Spectral Differential Imaging (ASDI) \citep{2023AJ....165..225F}, Angular Differential Imaging (ADI) \citep{2021AJ....161..244Z}, and Modified High-Resolution Spectral Differential Imaging (MHRSDI) \citep{2020A&A...644A.149X}. This heterogeneity complicates direct comparisons across targets and surveys, and requires careful cross-calibration \citep[see Sect.~4.3 of][]{2021AJ....161..244Z}.

Here we present a systematic H$\alpha$ search for accreting protoplanets using archival VLT/MUSE observations of 60 protoplanetary disks, increasing the sample size of previous H$\alpha$ searches by a factor of three \citep[cf.][and references therein]{2026arXiv260409526C}. We analyze the full sample with a uniform reduction and detection-limit framework.\footnote{The starlight-subtracted H$\alpha$ data cubes and detection-limit curves for all 60 disks are available on \dataset[Figshare]{https://doi.org/10.6084/m9.figshare.35107117} \citep{li_2026_figshare}.} We validate our search by recovering the known accreting protoplanets PDS~70~b and c, as well as previously confirmed planetary-mass and stellar companions in the sample that fall within our field of view. 
The size and uniformity of this census enable a population-level assessment of whether accreting planets with H$\alpha$ luminosities comparable to those of PDS~70~b/c or WISPIT~2b are common.

\section{Sample}

Our sample was assembled from archival MUSE programs targeting protoplanetary disks, providing a full census of 60 disks. 
Table~\ref{tab:obs_log} summarizes the program ID and key observing parameters 
for each target, and the distribution of observation years is shown in
Figure~\ref{fig:obs_year_hist}. 
The physical properties of the targets, including distances, extinctions, stellar masses, and accretion rates, are reported in Table~\ref{tab:target_info}. The targets span distances of 60.1--350.5\,pc, visual extinctions of \(A_V=0.0\)--14.0\,mag, stellar masses of \(0.15\)--\(2.60\,M_\odot\), and reported stellar accretion rates of \(\log(\dot{M}_{\rm acc}/M_\odot\,{\rm yr}^{-1})=-10.48\) to \(-6.40\). At least 85\% of the targets host substructures in millimeter continuum emission, including cavities, rings, and asymmetries (Figure~\ref{fig:alma_disk_gallery}).
Although the individual programs had different goals, the combined dataset, processed with a uniform reduction and analysis framework, provides a uniquely large basis for searching for accreting planets in disks. 

\section{Data Reduction And Analysis}\label{sec:method}

We uniformly reduce and analyze the MUSE observations to search for H$\alpha$-emitting companions and quantify the sensitivity of each dataset. Our procedure consists of standard MUSE calibration and wavelength refinement (\S\ref{sec:data_reduction}), stellar subtraction with MHRSDI (\S\ref{sec:star_subtraction}), construction of H$\alpha$ signal-to-noise ratio (SNR) maps (\S\ref{sec:snr}), candidate selection (\S\ref{sec:candidate_selection}), and injection-and-recovery tests to derive throughput-corrected detection limits (\S\ref{sec:detection_limits}).

\subsection{Data Reduction}\label{sec:data_reduction}

Observations of all targets were made with the optical medium-resolution integral field spectrograph MUSE in the Narrow-Field Mode (NFM) using the GALACSI adaptive optics (AO) system \citep{2012SPIE.8447E..37S,2010SPIE.7736E..0LA}. As shown in Table~\ref{tab:obs_log}, the stellar full width at half maximum (FWHM) in these observations ranges from 37 to 246\,mas, with a median of 70\,mas. This broad range is due to variations in AO performance. The total exposure time for each object ranges from 320\,s (HD 100546) to 11610\,s (ET Cha), with a median of 1928\,s. The data are publicly available on the ESO archive.\footnote{\url{http://archive.eso.org/}} These MUSE NFM observations cover a field of view of $7.5^{\prime\prime} \times 7.5^{\prime\prime}$ with a spatial sampling of $25 \times 25$\,mas. They span 4650--9300\,$\mathrm{\AA}$ with a default spectral sampling of 1.25\,$\mathrm{\AA}$. However, the region at $\sim$5780--6050\,$\mathrm{\AA}$ is blocked in the MUSE products to avoid contamination from sodium emission associated with the Laser Guiding Star (LGS). The spectral resolution is $2484 \pm 5$ at 6500\,$\mathrm{\AA}$ \citep{2010SPIE.7735E..08B}. 


The data were calibrated using the ESO MUSE pipeline v2.10.16 \citep{2020A&A...641A..28W}. The MUSE calibration process consists of basic instrumental processing followed by on-sky post-processing. The basic processing includes bias subtraction, optional dark subtraction, flat-fielding, wavelength calibration, geometric calibration, and optional illumination correction. Because illumination correction can significantly improve the reduction quality for bright targets, especially for $m_R<9\,\mathrm{mag}$ \citep{2020A&A...644A.149X}, we applied it to all reductions. The on-sky post-processing includes flux calibration, sky subtraction, and astrometric calibration. After calibrating each science exposure, we registered and combined the exposures using their stellar centroids measured at H$\alpha$. For highly accreting sources, the central H$\alpha$ pixels were sometimes mildly or severely saturated. In those cases, we measured the stellar centroid in a nearby unsaturated continuum channel instead. The registered exposures were then combined to produce the final three-dimensional data cube, with two spatial dimensions and one spectral dimension.

The default MUSE wavelength calibration is based on daytime arc-lamp frames, whereas the science exposures are obtained at night. To compensate for possible wavelength zero-point offsets caused by changes in ambient temperature, the MUSE pipeline can refine the wavelength solution using two sky emission lines measured directly in the science exposures, at 5577.339 and 6300.304\,\AA. However, this sky-line correction can be unreliable when the sky lines are weak because of short integration times or contamination from bright stellar emission in the field \citep{2020AJ....159..222H,2020A&A...641A..28W}. We therefore did not apply the sky-line wavelength shift and the nominal wavelength calibration accuracy is \(0.4\,\)\AA.\footnote{\url{https://www.eso.org/sci/facilities/paranal/instruments/muse/doc/ESO-261650_MUSE_User_Manual.pdf}\label{fn:muse_manual}}

To further refine the relative wavelength alignment and reduce self-subtraction in the subsequent H$\alpha$ analysis, we applied an additional calibration step used in previous MUSE analyses \citep{2020A&A...644A.149X,2024ApJ...976...42J}. For each cube, we constructed a reference stellar H$\alpha$ template from the median spectrum of the brightest $\sim$1\% of spaxels. We then measured wavelength shifts by cross-correlating each spaxel spectrum with this template and applied the shifts to align the spectra to a common reference frame. For PDS~70, approximately 60\% of the spaxels required wavelength shifts smaller than $0.3\,$\AA.

For the following analysis, we extracted a $200\times200$ pixel region centered on the star, corresponding to $5.0^{\prime\prime}\times5.0^{\prime\prime}$. This field of view covers the stellar halo and the region used for the subsequent point-source search.

\subsection{Primary Star Subtraction}\label{sec:star_subtraction}

Starlight was subtracted using the MHRSDI method \citep{2019NatAs...3..749H,2020A&A...644A.149X}, a data-driven approach that models and removes the stellar spectrum in each spaxel. The correction addresses two classes of residuals: low-order chromatic trends and higher-order instrumental residuals. 

The low-order trend arises because the AO performance improves with wavelength, causing the ensquared energy within a fixed aperture to increase toward longer wavelengths (see the MUSE User Manual\textsuperscript{\ref{fn:muse_manual}}). As a result, individual spaxel spectra show an artificial rising continuum, which can be corrected through continuum normalization (see Figure A3 in \citealp{2020AJ....159..222H}). For this normalization, we applied a first-order Savitzky--Golay filter with a window of 101 spectral channels, corresponding to approximately $126\,\mathrm{\AA}$. However, when a local planetary H$\alpha$ signal is present, the output of the Savitzky--Golay filtering used for continuum normalization is biased by this planetary emission, such that the resulting continuum-normalized and starlight-subtracted spectra exhibit a reduced residual signal at H$\alpha$ and artificial negative wings in neighboring continuum channels \citep{2025A&A...703A.205J}. This effect is intrinsic to the filtering and normalization procedure, rather than to the low-order chromatic trend itself. To mitigate this self-subtraction, we masked the spectral region around H$\alpha$ (6555--6570$\,\mathrm{\AA}$) before continuum normalization \citep{2025ApJ...990L..42C}. 

To further suppress higher-order residuals from uncalibrated instrumental effects, we performed principal component analysis (PCA) on the residual spaxel spectra separately in six concentric annuli. The annuli had a constant radial width of approximately 16 spaxels ($0.40^{\prime\prime}$), extending from an inner radius of 3 spaxels ($75$\,mas), comparable to the median PSF FWHM of $70$\,mas, to an outer radius of 100 spaxels ($2.5^{\prime\prime}$). The number of principal components, $N_{\rm comp}$, dictates the aggressiveness of the subtraction and can affect both the achieved contrast and the apparent morphology of a point source. For bright companions that are clearly apparent before starlight subtraction, as well as for the already marginally visible companion GQ~Lup~b, PCA induces severe over-subtraction. We therefore omitted PCA, i.e., $N_{\rm comp} =0$.
For fainter known point sources and possible embedded planetary candidates, we optimized PCA by selecting $N_{\rm comp}\in\{0,1,2,3\}$ that provided the best overall sensitivity. Specifically, we first ranked the settings at each sampled angular separation by their $5\sigma$ H$\alpha$ line-luminosity limits, assigning rank~1 to the lowest limit. We then combined these ranks into a single score for each setting by summing four weighted terms. We gave 50\% of the weight to its mean rank across all sampled separations from $0.1^{\prime\prime}$ to $0.8^{\prime\prime}$. The remaining 50\% was split among its individual ranks at the sampled separations nearest $0.18^{\prime\prime}$ (PDS~70~b, 10\%), $0.23^{\prime\prime}$ (PDS~70~c, 10\%), and $0.31^{\prime\prime}$ (WISPIT~2b, 30\%) \citep{2020AJ....159..222H,2025ApJ...990L...9C}. We selected the setting with the lowest total score. When we halved or doubled one weight at a time and rescaled the other three to keep the total weight at 100\%, about 90\% of the targets retained their original $N_{\rm comp}$. This conservative PCA component range was chosen to improve sensitivity while preserving the point-source morphology required by the candidate-selection criteria below.

MHRSDI suppresses broadband features of a potential companion \citep{2019NatAs...3..749H} because its continuum is entangled with the low-order spectral trends and is therefore removed during the continuum-normalization step. 
In addition, a companion is detectable only if its H$\alpha$ spectrum differs sufficiently from the local stellar spectrum. A companion signal is more likely to be revealed after stellar subtraction when its H$\alpha$ line centroid has a velocity offset from that of the stellar line or when its line profile differs from that of the stellar line (e.g., Gaussian versus inverse P~Cygni). If the line centroids and profile shapes are similar, the H$\alpha$-to-continuum ratio becomes the main discriminant. If the H$\alpha$-to-continuum ratio of a companion is larger than that of the central star, the companion's H$\alpha$ emission may be detected as a positive point source in the residual image and a sharp emission line in the spectrum, given enough signal-to-noise ratio. Conversely, if the two are similar, the companion's H$\alpha$ emission will be well subtracted, resulting in a non-detection.
Similarly, disk structures whose H$\alpha$-to-continuum ratio differs from that of the stellar spectrum may appear as positive or negative residuals in the final images.

At H$\alpha$, the MUSE resolving power is $R\simeq2500$, corresponding to an instrumental line spread function (LSF) with a FWHM of $\sim$2.6$\,\mathrm{\AA}$, sampled by approximately three spectral channels. We therefore constructed the final H$\alpha$ images by averaging the three wavelength channels centered on H$\alpha$ at 6561.50, 6562.75, and 6564.00\,$\mathrm{\AA}$. These final images are shown in Figure~\ref{fig:flux_gallery}.

\subsection{Signal-to-noise Ratio}\label{sec:snr}

To search for potential candidates, we constructed SNR maps from the three-channel combined H$\alpha$ images described above. 
We adopted square photometric apertures following previous MUSE H$\alpha$ analyses \citep{2019NatAs...3..749H,2020AJ....159..222H,2020A&A...644A.149X}. The aperture side length was set to the empirical angular resolution of each dataset, taken here to be the point spread function (PSF) FWHM. The PSF FWHM was measured from Moffat-profile fits to the stellar PSF at H$\alpha$ since the Moffat function provides a good empirical description of the MUSE PSF.\textsuperscript{\ref{fn:muse_manual}} For targets whose stellar PSF is saturated at H$\alpha$, we instead measured the PSF FWHM in nearby unsaturated continuum channels. The resulting PSF FWHM values are listed in Table~\ref{tab:obs_log}.

For each pixel in the final H$\alpha$ image, we treated the pixel center as a trial source location and integrated the flux within an aperture centered on that pixel. We then placed a series of non-overlapping reference apertures of identical size along an annulus at the same angular separation from the star. These reference apertures were uniformly distributed in position angle. The local background was estimated as the mean flux of the reference apertures, and the local noise $\sigma$ was estimated as the standard deviation of those reference-aperture fluxes. To avoid contamination, we masked any known sources within the annulus; for example, when calculating $\sigma$ 
for PDS~70~b, we excluded the region within $2\times$FWHM of PDS~70~c. For CS~Cha~B, we masked four azimuthal sectors, each approximately $20^\circ$ wide and aligned with the IFU slices, when estimating the local background and noise to avoid contamination by slice-related residual structures (see Figure~1 in \citealp{2020A&A...640L..12H}).

\begin{figure}
\centering
\includegraphics[width=1\linewidth]{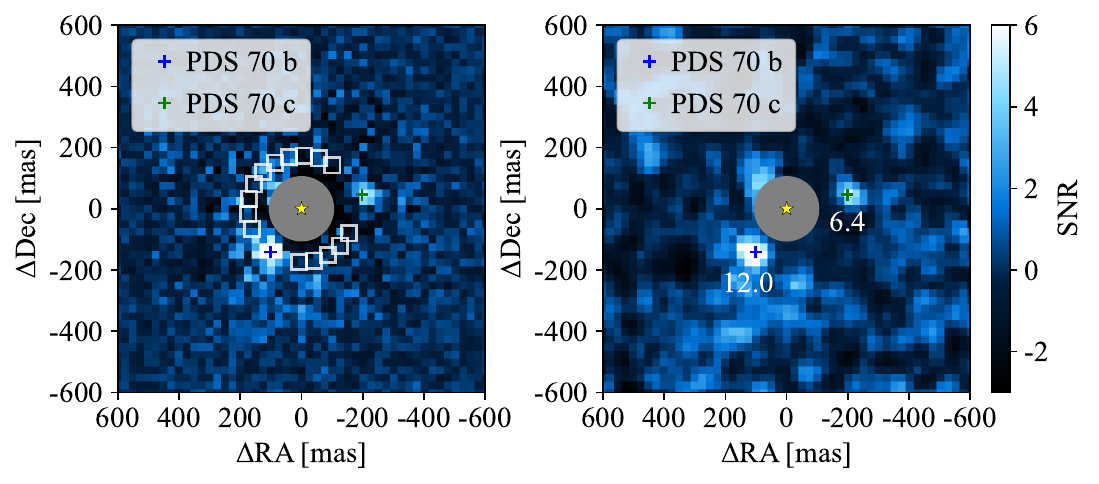}
\caption{SNR estimation and SNR map for the three-channel combined H$\alpha$ image of PDS~70. Left: Illustration of the SNR measurement. The blue and green crosses mark the centroid positions of PDS~70~b and PDS~70~c, respectively. The white boxes indicate a set of non-overlapping square apertures, each with a size comparable to the FWHM. These are placed uniformly at the same angular separation as PDS~70~b to estimate the local background and speckle noise. Right: SNR map for the three-channel combined H$\alpha$ image. PDS~70~b and PDS~70~c are significantly detected, with peak SNRs of 12.0 and 6.4, respectively.}
\label{fig:SNR_PDS70}
\end{figure}

The SNR assigned to each pixel was then computed using Equation~(9) of \cite{2014ApJ...792...97M}, which compares the trial-aperture flux with the local background and local noise $\sigma$ while correcting for small-sample statistics. Repeating this calculation for every pixel yielded the final SNR map. For PDS~70, Figure~\ref{fig:SNR_PDS70} shows that PDS~70~b and c are significantly detected, with SNRs of 12.0 and 6.4, respectively.

\subsection{Candidate Selection Criteria}\label{sec:candidate_selection}

To identify candidates while minimizing false positives, we applied the following criteria:\\
(i) \textit{SNR threshold}: the peak SNR in the SNR map must exceed 5, and the mean of the spectral SNRs in the three channels around H$\alpha$ must exceed 5, where the SNR for each individual channel is calculated following \cite{2020AJ....159..222H}; \\
(ii) \textit{spatial and spectral consistency}: 
each candidate must be spatially consistent with a point source and spectrally consistent with H$\alpha$ line emission. Spatial consistency was assessed by fitting a Moffat-plus-background model and requiring a positive Moffat amplitude and a fitted Moffat FWHM between 0.5 and 2 times the stellar FWHM. Spectral consistency required the line profile to span at least three spectral channels near H$\alpha$; and\\
(iii) \textit{robustness}: each candidate must be recovered when the MHRSDI reduction is repeated with different annulus settings, $\mathrm{annulus}=5, 6,$ and $7$.

\subsection{Detection Limits Measurement}\label{sec:detection_limits}

We derived detection limits by converting the local $5\sigma$ noise level in the final three-channel combined H$\alpha$ images into apparent point-source H$\alpha$ line-flux limits.

To account for missing flux, we applied two corrections. The first is an aperture correction, which accounts for flux outside the square extraction aperture because of the finite PSF size and sub-unity Strehl ratio. The aperture-correction factor, listed in Table~\ref{tab:obs_log}, is defined as the ratio of the total stellar flux measured within a circular aperture of radius 70 pixels to the flux measured within a square aperture whose side length is the stellar FWHM.

The second is a throughput correction, which accounts for flux loss caused by over-subtraction during the MHRSDI reduction. To derive this correction, we performed injection-and-recovery tests. The injected planet PSF was taken from the stellar PSF at H$\alpha$, or from nearby unsaturated continuum channels when the stellar H$\alpha$ core was saturated. The injected planet spectrum was assumed to be a Gaussian line profile centered at the stellar H$\alpha$ wavelength, with a FWHM of $120\,\mathrm{km\,s^{-1}}$, approximately matching the MUSE instrumental FWHM at H$\alpha$ for $R\simeq2500$. This line profile is sampled by approximately three spectral channels. At each trial location, the injected planet flux was chosen to be slightly brighter than the local $5\sigma$ limit. To avoid cross-contamination, we injected only one planet at a time. The injection grid was sampled with azimuthal steps of $90^\circ$ and radial steps of 1.5 spaxels. After processing each injected cube with the same MHRSDI settings, we measured the recovered planet flux and computed the throughput, $T$, as the ratio of recovered to injected flux. The throughput was then azimuthally averaged at each radius, and the corresponding detection limits were divided by this averaged throughput. 
This procedure was repeated across a grid of PCA components to determine the optimal parameters that yield the best overall sensitivity, as described in \S\ref{sec:star_subtraction}.

After applying the aperture and throughput corrections, we corrected the apparent line-flux limits for foreground stellar extinction at H$\alpha$, derived from the $A_V$ values listed in Table~\ref{tab:target_info} using the extinction law of \citet{1989ApJ...345..245C} with $R_V=3.1$. We then converted the corrected flux limits into H$\alpha$ line-luminosity limits using the target distances listed in Table~\ref{tab:target_info}.

\section{Results}\label{sec:res}

We present the results of our search in two parts. We first report the companions recovered in the MUSE data and describe the new H$\alpha$ candidate around HD~34282 (\S\ref{sec:candidates}). We then use the detection limits across the full sample to assess the occurrence rates of H$\alpha$-bright accreting protoplanets using PDS~70~b, PDS~70~c, and WISPIT~2b as empirical benchmarks (\S\ref{sec:occurrence}).

\subsection{Candidates}\label{sec:candidates}

We applied our candidate-selection criteria to the full sample of 60 protoplanetary disks to identify potential point sources. Within a separation range of $0.1^{\prime\prime}$ to $2.5^{\prime\prime}$, this sample hosts a number of well-known companions, including the confirmed protoplanets PDS~70~b and c \citep{2018ApJ...863L...8W,2018A&A...617A..44K,2019NatAs...3..749H}, the planetary-mass companion GQ~Lup~b \citep{2005A&A...435L..13N,2023A&A...676A.123D}, and stellar or substellar companions, namely CS~Cha~B, ET~Cha~B, HP~Cha~B/C, HT~Lup~B, GG~Tau~Ab, HD~100453~B, CIDA~9B, ZZ~Tau~B and V1000~Tau~B \citep{2020A&A...640L..12H,
2018A&A...616A..79G,
2020A&A...642A.119G,
2023A&A...672A.145Z,
2024ApJ...976...42J,
2014A&A...565L...2D,
2006A&A...445..331C,
2019A&A...628A..95M,
2022MNRAS.515..796B,
2017A&A...603A..74C}. 

\begin{figure*}[t!]
\centering
\includegraphics[scale=1]{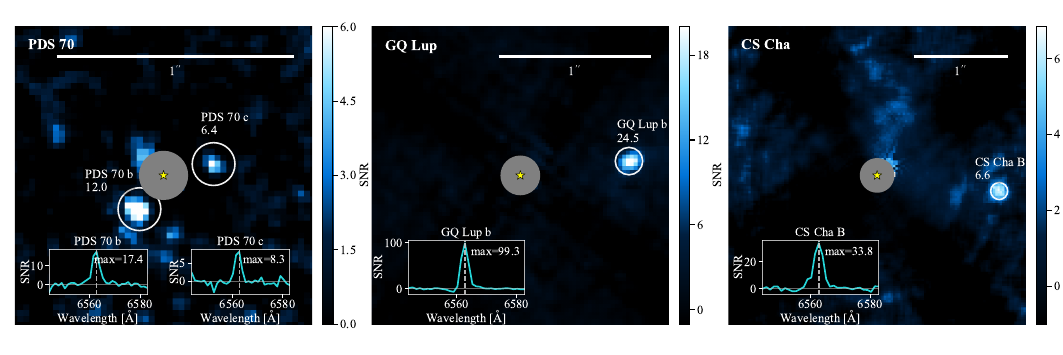}
\caption{SNR maps of known protoplanets, planetary-mass companions and stellar companions in our sample that become clearly visible only after starlight subtraction. Each panel shows the SNR map for one target passing our candidate-selection criteria. Yellow stars mark the central stellar positions, while the central gray regions indicate areas excluded from the analysis. White circles mark detected point sources, with source names and peak SNRs labeled nearby. Insets show the extracted H$\alpha$ spectra in cyan, with the maximum spectral SNR indicated. White scale bars denote 1$^{\prime\prime}$, and color bars give the SNR scale. 
}
\label{fig:candidate_gallery}
\end{figure*}

Notably, our reduction and selection procedure successfully recovered all these known companions that fall within the adopted separation range. Figure~\ref{fig:candidate_gallery} shows a subset of these recoveries, focusing on faint companions that become clearly visible only after starlight subtraction; companions already apparent in the data before subtraction are not shown.

\begin{figure*}[t!]
\centering
\includegraphics[width=1\linewidth]{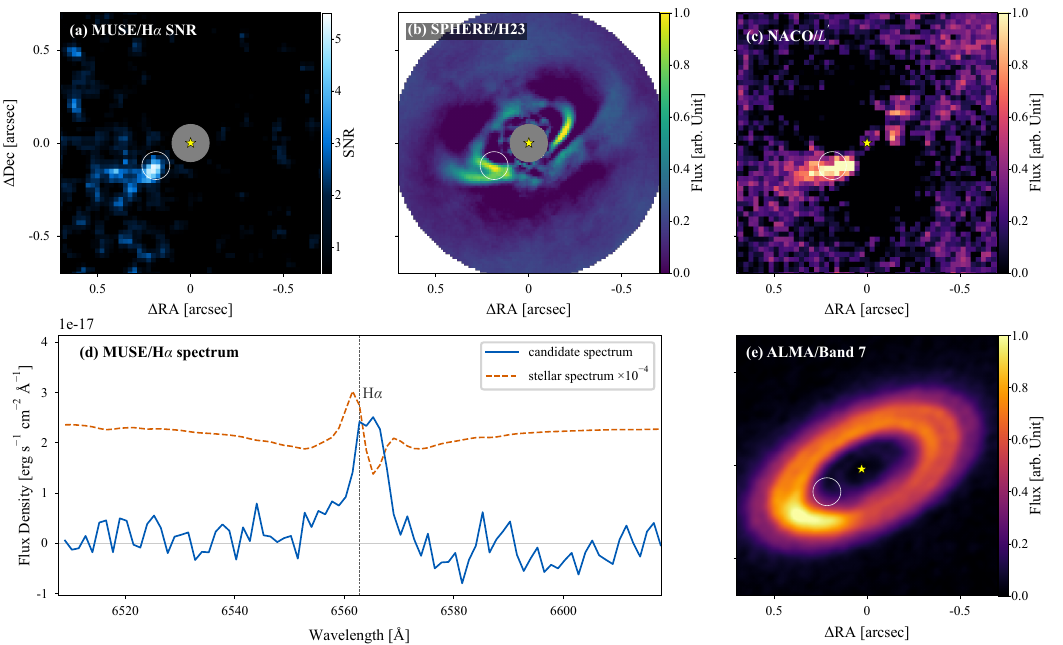}
\caption{Multi-wavelength observations of the HD~34282 disk and candidate companion, CC1. In all image panels, the yellow star marks the central star and the white circle marks the candidate position measured from the MUSE data.
\textbf{(a)} MUSE H$\alpha$ SNR map from observations taken on 2019 Nov 13, showing a candidate point source detected at SNR $=5.3$. The gray circular region shows the area excluded from the analysis.
\textbf{(b)} Archival VLT/SPHERE/IRDIS H23 total intensity image taken on 2015 Oct 26 after RDI processing \citep{2022A&A...666A..32X}, showing a localized brightness enhancement spatially coincident with the H$\alpha$ candidate. 
\textbf{(c)} Archival VLT/NACO $L^{\prime}$-band image taken on 2016 Nov 7 after ADI processing \citep{2023A&A...669A.145C}, showing a localized brightness enhancement spatially coincident with the H$\alpha$ candidate. 
\textbf{(d)} Extracted MUSE spectrum at the candidate position (blue), compared with the scaled stellar spectrum (orange dashed line). The candidate exhibits a distinct H$\alpha$ emission feature that is not consistent with stellar or disk-scattered light.
\textbf{(e)} ALMA Band~7 continuum image of the HD~34282 disk \citep{2026ApJ..1001..124M}, revealing a large dust cavity. The H$\alpha$ candidate lies close to the outer edge of the cavity. 
}
\label{fig:HD34282}
\end{figure*}

In addition, we identify only one new companion candidate, CC1, around HD~34282, a Herbig Ae star at $309\pm2$\,pc with $M_\ast\approx1.9\,M_\odot$ and an age of $\sim$8.9\,Myr \citep{Asensio2021,2017A&A...607A..55V,Gaia}. The candidate has an SNR of 5.3, at a position angle (PA) of $122^\circ \pm 6^\circ$, and a projected separation of $227 \pm 25$\,mas ($70.2 \pm 7.7$\,au), placing it inside the disk cavity seen in millimeter continuum emission \citep[][Figure~\ref{fig:HD34282}e]{2026ApJ..1001..124M}. If CC1 is coplanar with the disk, we derive a deprojected separation of $71.9 \pm 8.2$\,au. 

This location is also broadly consistent with a DBNets2.0 analysis of the exoALMA dust continuum, which used a machine-learning framework trained on hydrodynamical simulations to identify possible planet--disk interaction signals \citep{2025ApJ...984L...9C,2026ApJ..1000L..16R}. That analysis found that the HD~34282 disk substructure favors a putative planet of a few $M_{\rm J}$ within the cavity.

Moreover, archival VLT/SPHERE H23-band and VLT/NACO $L^{\prime}$-band images show a localized brightness enhancement southeast of the star, spatially coincident with CC1 \citep[][Figure~\ref{fig:HD34282}b and c]{2022A&A...666A..32X,2023A&A...669A.145C}. 
In the SPHERE data, CC1 is adjacent to a single-arm spiral, while hot-start evolutionary models place an upper mass limit of $\sim$10$\,M_{\rm J}$ at its location \citep{2021A&A...649A..25D,Asensio2021}.
This enhancement resembles the early infrared detection of PDS~70~c, where the planetary signal was entangled with local disk emission \citep{2019NatAs...3..749H}. 
However, the optical spectrum resolves this ambiguity: CC1 exhibits a distinct line-like H$\alpha$ emission that cannot be explained by either the stellar profile or disk-scattered starlight (Figure~\ref{fig:HD34282}d), making it a highly compelling candidate for follow-up.

The apparent H$\alpha$ line flux of candidate CC1, $(1.30 \pm 0.12)\times10^{-15}\,
\mathrm{erg\,s^{-1}\,cm^{-2}}$, is comparable to that of WISPIT~2b and exceeds the 2024 measurements of PDS~70~b and c by factors of $\sim$4 and $\sim$3, respectively \citep{2025AJ....169...35C}. This comparison is notable because HD~34282 is substantially farther away at $309$\,pc compared with $112$\,pc for PDS~70 and $133$\,pc for WISPIT~2 \citep{Gaia}. 
Neglecting local extinction and adopting a radius of $R_p=2\,R_{\rm J}$, the measured H$\alpha$ luminosity implies $M_p\,\dot{M}_p=7.6\times10^{-8}\,M_{\rm J}^2\,{\rm yr}^{-1}$, using the H$\alpha$--accretion conversion adopted by \cite{2025AJ....169...35C}. Combining this constraint with the DBNets2.0 mass estimate of $M_p=3\,M_{\rm J}$ \citep{2026ApJ..1000L..16R} yields $\dot{M}_p=2.5\times10^{-8}\,M_{\rm J}\,{\rm yr}^{-1}$, approximately an order of magnitude higher than the rates inferred for the currently confirmed accreting protoplanets. 

In addition, HD~34282 has a shallower millimeter-continuum cavity and a less-depleted gas cavity than PDS~70 \citep{2021ApJ...916L...2B,2026ApJ..1001..124M, 2025ApJ...984L...9C,2023ApJ...948...60L,2024ApJ...964..190L,2023A&A...670A.154W}. These properties suggest that CC1 may be more deeply embedded, and that its intrinsic H$\alpha$ luminosity and accretion rate could be even higher than estimated above.
If confirmed as a planet, CC1 would therefore probe a regime of exceptional H$\alpha$ luminosity, providing a rare test case for protoplanetary accretion in the higher-mass Herbig Ae environment of HD~34282.

\subsection{Occurrence Rate Estimation}\label{sec:occurrence}

\begin{figure*}[t!]
\centering
\includegraphics[scale=1]{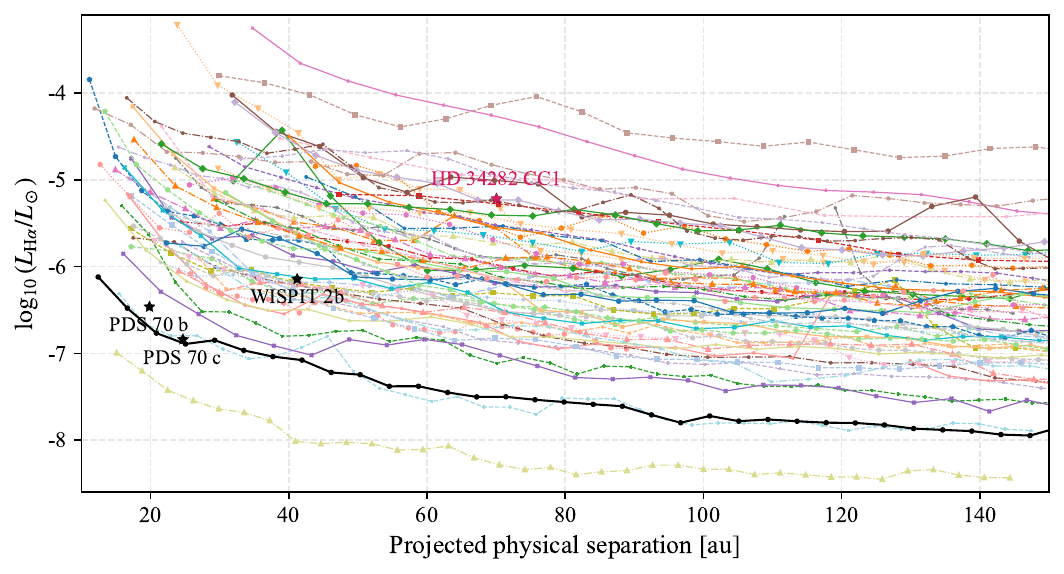}
\caption{Throughput- and stellar-extinction-corrected $5\sigma$ detection limits on H$\alpha$ line luminosity as a function of projected separation. Each colored curve corresponds to one disk in our sample.
The thick black curve shows the MUSE observation of PDS~70. Black stars mark the benchmark H$\alpha$ line luminosities of PDS~70~b and c measured in this work, and of WISPIT~2b \citep{2025ApJ...990L...9C}. The magenta star marks the H$\alpha$ line luminosity of candidate CC1 in HD~34282 measured in this work. The underlying data are available on\dataset[Figshare]{https://doi.org/10.6084/m9.figshare.35107117}.}

\label{fig:contrast_curve}
\end{figure*}

Figure~\ref{fig:contrast_curve} shows the throughput- and stellar-extinction-corrected $5\sigma$ detection limits on H$\alpha$ line luminosity for all targets. 
For a given observation, a putative planet is detectable only if its H$\alpha$ line luminosity lies above the corresponding detection-limit curve.

To date, the most secure H$\alpha$-emitting accreting protoplanets are PDS~70~b, PDS~70~c \citep{2019NatAs...3..749H}, and WISPIT~2b \citep{2025ApJ...990L...9C}. We therefore use these three objects as empirical benchmarks to interpret our detection limits.

We use the detection limits in Figure~\ref{fig:contrast_curve} to constrain the fraction $p$ of disks hosting at least one planet no fainter in H$\alpha$ than a given benchmark within projected separations of 40--100\,au. We adopt 40\,au as the inner boundary because detection limits generally rise steeply at smaller separations, making sensitivity strongly separation-dependent; this boundary also approximately matches WISPIT~2b's projected separation of 41\,au. For each benchmark, we retain only observations whose $5\sigma$ detection-limit curves lie below the benchmark luminosity throughout this interval. Treating these $N_{\rm sens}$ disks as independent Bernoulli trials, the one-sided 95\% upper confidence bound $p_{95}$ satisfies
\begin{equation*}
    P(X\leq k\mid p=p_{95})=0.05,
    \qquad X\sim{\rm Binomial}(N_{\rm sens},p),
\end{equation*}
where $k$ is the number of disks with at least one detected planet satisfying these luminosity and separation criteria \citep{Scholz2007ConfidenceB}.

For planets no fainter in H$\alpha$ than WISPIT~2b, $N_{\rm sens}=20$. No such planet is detected in this sensitivity-selected subsample ($k=0$), yielding $p_{95}\simeq0.14$. Thus, at 95\% confidence, fewer than about one in seven disks hosts such a planet within the adopted interval.

At the fainter H$\alpha$ luminosities of PDS~70~b and c, only six and two observations, respectively, satisfy the same sensitivity criterion. Most archival observations do not reach the sensitivity achieved for PDS~70, which benefits from its proximity and weak stellar emission near H$\alpha$ (Appendix~\ref{sec:PDS70}). The known PDS~70 planets themselves lie inside 40\,au and therefore do not count as detections within the adopted interval. These small sensitive samples leave the occurrence of planets at these fainter luminosities weakly constrained.

\section{Discussion}

We discuss the implications of our results in two parts. 
We first compare our occurrence-rate definition with those adopted in previous infrared surveys, and then examine how physical scenarios for H$\alpha$ non-detections and sample selection affect the interpretation of our constraints (\S\ref{sec:nondetection}).
We then use our H$\alpha$ limits to constrain the extent to which embedded planets can intercept disk accretion flows before they reach the star (\S\ref{sec:interception}).

\subsection{Interpretation of Non-detections}\label{sec:nondetection}

\begin{figure*}[t!]
\centering
\includegraphics[scale=0.68]{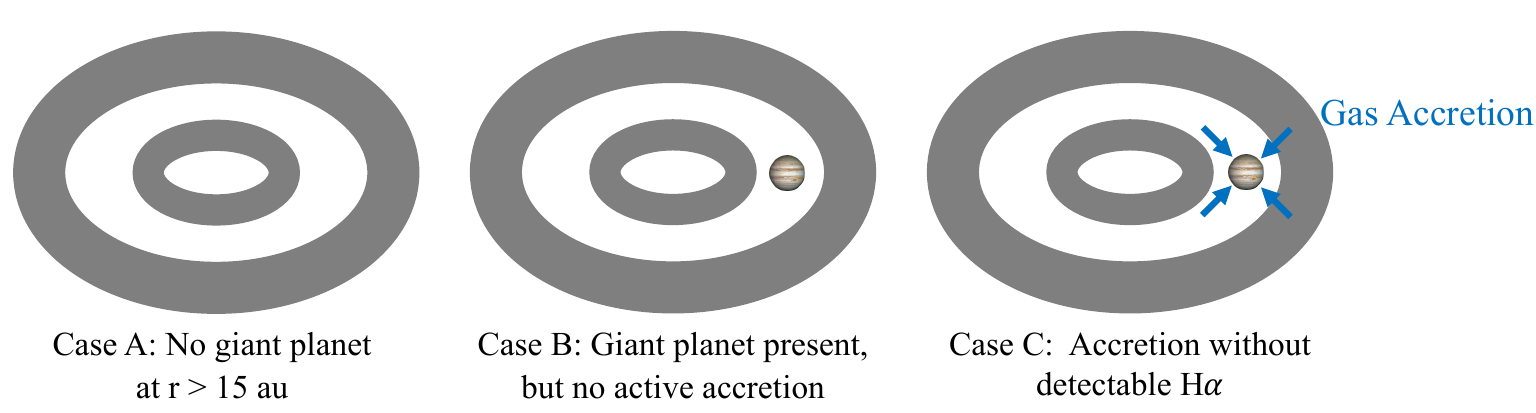}
\caption{Physical interpretations of H$\alpha$ non-detection in a disk. Case A represents a disk with no embedded giant planet; substructures may arise from nonplanetary processes or lower-mass planets. Case B represents a disk with an embedded giant planet that is not actively accreting at the time of observation and therefore produces no detectable H$\alpha$ emission. Case C represents a disk in which gas accretion onto a giant planet is ongoing, but H$\alpha$ emission remains undetectable because the intrinsic line luminosity is weak, the emergent flux is attenuated by circumplanetary or circumstellar material, or both. 
} 
\label{fig:four_cases}
\end{figure*}



In our sample of 60 protoplanetary disks, we recover the known accreting protoplanets PDS~70~b and c, as well as several previously confirmed planetary-mass and stellar or substellar companions, but identify only one new companion candidate, CC1, around HD~34282. Taken together, these results suggest that detectable H$\alpha$-bright accreting giant protoplanets are uncommon in our sample.

For context, our $14\%$ upper limit for planets no fainter in H$\alpha$ than WISPIT~2b at projected separations of 40--100\,au is broadly comparable to the few-to-ten percent occurrence rates inferred for wide-orbit giant planets in direct-imaging surveys of more evolved systems \citep{2019AJ....158...13N,2021A&A...651A..72V}. These infrared surveys probe thermal emission, whereas our limit concerns H$\alpha$-bright accreting planets. Previous infrared occurrence-rate analyses (e.g., GPIES, SHINE, NaCo-ISPY) include observations sensitive to planets over only part of the mass (or temperature) and separation ranges considered, weighting their contribution according to assumed distributions of planetary and orbital properties \citep{2019AJ....158...13N,2021A&A...651A..72V,2023A&A...669A.145C}. The H$\alpha$ luminosity distribution of forming planets, however, remains poorly constrained because of the limited number of confirmed detections, uncertain accretion physics, variable or episodic accretion, and local extinction, as discussed below. 
We therefore restrict our analysis to observations whose $5\sigma$ detection-limit curves lie below each benchmark luminosity throughout projected separations of 40--100\,au (\S\ref{sec:occurrence}). Under our approximation that planets above these limits are detectable, each selected sensitive disk would yield a detection if it hosted at least one qualifying planet, regardless of the distribution of planetary luminosities and projected separations within these bounds. At the cost of discarding information from partially sensitive observations, our constraint on the occurrence rate is therefore independent of the distribution of H$\alpha$ luminosity and projected separation within these bounds.

The physical interpretation of these constraints also depends on why planets remain undetected in H$\alpha$. This observational rarity should not be interpreted directly as the intrinsic rarity of forming giant planets. For any individual disk, an H$\alpha$ non-detection beyond $0.1^{\prime\prime}$, corresponding to a projected separation of roughly $15$\,au, can arise from three broad scenarios (Figure~\ref{fig:four_cases}):


\textit{Case A: No giant planet is present.}
In this case, observed disk substructures may instead arise
from nonplanetary disk processes
\citep[e.g.,][]{2023ASPC..534..423B,2015ApJ...812L..32D,2021MNRAS.505.1162J,2022ApJ...924L..31J}
or perturbations induced by lower-mass planets, such as super-Earths
\citep{2017ApJ...843..127D,2017ApJ...850..201B}. Owing to their low masses and potentially inflated radii, these young planets may have free-fall velocities below $\sim30\,\mathrm{km\,s^{-1}}$, the approximate threshold for hydrogen-line emission in accretion-shock models \citep{2018ApJ...866...84A}.

\textit{Case B: A giant planet is present but not actively accreting at the time of observation.} 
Giant planets acquire much of their mass during an early phase of rapid growth, either through runaway gas accretion in the core-accretion framework \citep{1996Icar..124...62P,1980PThPh..64..544M} or through rapid assembly associated with gravitational instability \citep[e.g.,][]{2016ARA&A..54..271K}. The currently inferred accretion rates of the three confirmed accreting protoplanets, PDS~70~b, PDS~70~c, and WISPIT~2b, are too low to assemble their measured masses within the ages of their host systems if sustained at their present values \citep{2025AJ....169...35C,2025ApJ...990L...9C}. For example, WISPIT~2b's measured accretion rate, $\dot{M} \approx 2.3 \times 10^{-12}\,M_{\odot}\,\mathrm{yr}^{-1}$, together with its measured mass of $M_p \approx 5.3\,M_{\mathrm{J}}$, implies a mass-doubling timescale of $\sim$2\,Gyr, far longer than the $\sim$5\,Myr age of the system \citep{2025ApJ...990L...9C}. 
These planets may therefore have accreted at higher rates in the past, and their low present-day accretion rates may mark the end of their main growth phase \citep[e.g.,][]{2019MNRAS.490.4334G}. Alternatively, they may be observed in temporary low states within an episodic or variable accretion cycle \citep{2020ApJ...895...48B}; such variability has been observed for the PDS~70 planets \citep{2025ApJ...980L..39Z,2025AJ....169...35C}. However, if a large fraction of the disks in our sample host planets at detectable separations, explaining the non-detection of all but the PDS~70 planets and possibly HD~34282~CC1 through episodic accretion alone would require the detectable high-accretion phase to have a very low duty cycle.

\textit{Case C: A giant planet is actively accreting, but its H$\alpha$ emission is not detectable.} This case includes two main possibilities. First, the intrinsic H$\alpha$ luminosity is weak. If magnetospheric accretion is inefficient or absent, giant planets may remain faint at H$\alpha$, or even entirely invisible, while undergoing substantial mass growth, because only a small fraction of the net mass flux into the Hill sphere may produce observable accretion tracers \citep{2025arXiv251000138M}. In this model, the maximum H$\alpha$ line luminosity is only $\sim10^{-7}\,L_{\odot}$, roughly independent of planet mass, which is comparable to the deepest limits reached in our survey but below the detection limits achieved for most targets and separations. A second possibility is attenuation by local material. Even if a planet produces strong H$\alpha$ emission, the emergent line flux can be substantially reduced by circumplanetary or circumstellar material along the line of sight \citep{2020MNRAS.492.3440S,2020ApJ...902..126S,2022A&A...657A..38M,2025AJ....170..317C,2022MNRAS.510.1657C}. Direct measurements in the gap of AS~209 suggest that the local disk extinction can reach $A_{\mathrm{H}\alpha}\approx4.2$\,mag, implying that even a planet with intrinsic properties similar to PDS~70~b/c or WISPIT~2b could fall below our detection threshold \citep{2025AJ....170..317C}. This obscuration becomes even more severe for possible embedded protoplanets. For instance, MWC~758~c allows a highly extincted, hot planet interpretation with $A_{\mathrm{H}\alpha}$ of order tens of magnitudes \citep{2023NatAs...7.1208W}, while the H$\alpha$ variability of AB~Aur~b can be interpreted as variable line-of-sight extinction of up to $\Delta A_{\mathrm{H}\alpha}\approx2$\,mag \citep{2022NatAs...6..751C,2025AJ....169..258B}.

These obscured planets may nevertheless remain detectable in the infrared, where dust extinction is weaker. 
Models predict that embedded accreting protoplanets can outshine the surrounding circumstellar disk at $\sim$\,2--10\,$\mu$m \citep{2025MNRAS.537.2945C}. Thermal infrared searches, such as the $L'$-band NaCo-ISPY survey \citep{2023A&A...669A.145C}, may therefore complement H$\alpha$ observations by probing dust-obscured accreting planets.

If Case A dominates, the non-detections would directly reflect a low occurrence rate of giant companions at the probed separations, and the occurrence rate inferred from the H$\alpha$ survey would be close to the intrinsic occurrence rate. If hidden planets are common, that is, if Cases B or C dominate, then the intrinsic occurrence rate of forming giant planets could be higher than the occurrence-rate limits inferred here for H$\alpha$-bright planets. 
In these cases, our constraints should be interpreted not as limits on all forming giant planets, but as limits on the fraction of disks hosting at least one planet that is no fainter in H$\alpha$ than WISPIT~2b within projected separations of 40--100\,au, is actively accreting, produces observable H$\alpha$ emission, and is not strongly obscured.

Beyond these physical uncertainties in H$\alpha$ detectability, our archival sample is biased toward large, bright disks, 85\% of which show substructures. Our sample therefore does not represent the broader disk population, which includes many compact or faint disks \citep{2019MNRAS.482..698C,2024A&A...685A..53G}. If the substructures in large disks are carved by wide-separation giant planets \citep[e.g., HD~97048 and HD~163296;][]{2019NatAs...3.1109P,2018ApJ...860L..13P}, then our sample may preferentially select disks hosting such planets.

This selection also favors higher-mass hosts, since higher-mass stars tend to host brighter, more extended disks \citep{2013ApJ...771..129A,2016ApJ...828...46A,2018ApJ...865..157A}. Our targets have a median stellar mass of $0.9\,M_\odot$, with only $8\%$ having masses of $0.4\,M_\odot$ or less (Table~\ref{tab:target_info}). By comparison, approximately two-thirds of disk-bearing stars in Taurus have masses below $0.4\,M_\odot$ \citep{2024A&A...685A..53G}. Direct-imaging surveys of more evolved systems also find wide-orbit giant planets to be more common around higher-mass hosts \citep{2021A&A...651A..72V}. If a similar stellar-mass dependence holds for H$\alpha$-bright protoplanets, our upper limits may be conservative for the broader population of disk-bearing stars.

\subsection{Implications for Planetary Interception of Stellar Accretion Flows} \label{sec:interception}

\begin{figure}
\centering
\includegraphics[width=0.98\linewidth]{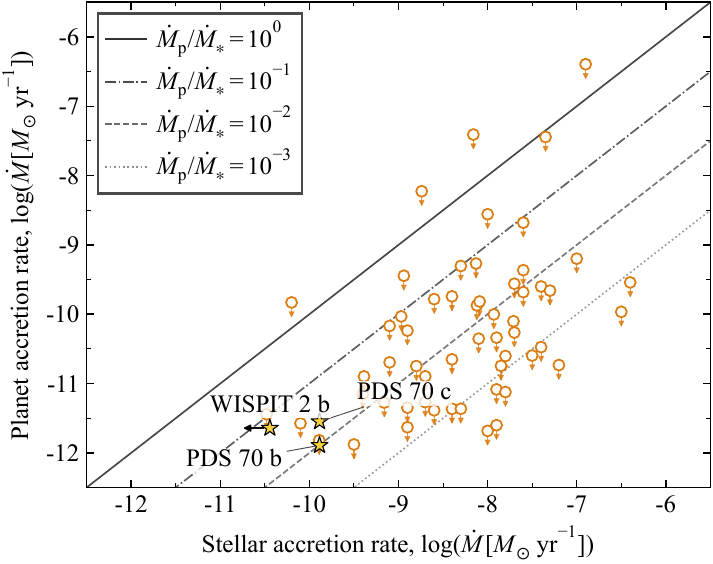}
\caption{Planetary mass-accretion-rate upper limits compared with the measured stellar mass-accretion rates for the targets in our sample. Orange circles with downward arrows show the planetary upper limits inferred from our H$\alpha$ luminosity limits, assuming a fiducial PDS~70~c-like planet with $M_p=2\,M_{\rm J}$ and $R_p=1.3\,R_{\rm J}$, following the conversion adopted in \cite{2025AJ....169...35C}. Diagonal lines denote constant planet-to-star accretion-rate ratios, $\dot{M}_{p}/\dot{M}_{\ast}=1$--$10^{-3}$. Yellow stars mark the reported accretion rates of PDS~70~b and c \citep{2025AJ....169...35C} and WISPIT~2b \citep{2025ApJ...990L...9C}. The left arrow for WISPIT~2b indicates a stellar accretion upper limit of $\dot{M}_{\ast}<3.6\times10^{-11}\,M_{\odot}\,{\rm yr}^{-1}$ \citep{2026arXiv260720649S}.
}
\label{fig:stellar_macc_hist_with_planet_upper_limits}
\end{figure}

The occurrence-rate interpretation above treats our H$\alpha$ limits primarily as detection thresholds for H$\alpha$-bright planets. These same limits can also be used to constrain the dynamical impact of embedded planets, particularly their ability to intercept the disk accretion flow before it reaches the star.  
We derive upper limits on the planet mass-accretion rate from our H$\alpha$ detection limits following the framework of \cite{2025AJ....169...35C}. 
This conversion is regime dependent \citep{2019ApJ...885...94T,2012A&A...548A..56R}. We use the empirical relation for very-low-mass accretors in the higher-accretion regime and the modified planetary-mass relation for the low-accretion regime to obtain accretion-luminosity limits, following Equations~(5) and (6) of the adopted framework \citep{2025AJ....169...35C}. 
These luminosity limits are subsequently translated into mass-accretion-rate limits using Equation~(7) of the same framework \citep{1998ApJ...492..323G}. For a fiducial PDS~70~c-like planet with $M_p=2\,M_{\rm J}$ and $R_p=1.3\,R_{\rm J}$, as adopted by \citet{2025AJ....169...35C}, Figure~\ref{fig:stellar_macc_hist_with_planet_upper_limits} shows that the resulting planetary accretion-rate limits are systematically lower than the measured stellar accretion rates, typically by at least two orders of magnitude. This conclusion remains unchanged when adopting PDS~70~b-like \citep{2025AJ....169...35C} or WISPIT~2b-like \citep{2025ApJ...990L...9C} masses and radii, which yield accretion-rate limits approximately a factor of two lower.

Theoretical models have long suggested that embedded giant planets can efficiently intercept disk accretion flows. This efficiency is often characterized by the planet-to-star accretion ratio, $E \equiv \dot{M}_{p}/\dot{M}_{\ast}$, where $\dot{M}_{p}$ and $\dot{M}_{\ast}$ are the planetary and stellar accretion rates, respectively. Simulations have found $E\gtrsim1$, implying that a substantial fraction of the disk accretion flow may be diverted onto the planet \citep[e.g.,][]{2006ApJ...641..526L,2014ApJ...789...59O,2011ApJ...729...47Z,2016ApJ...823...48T}.

Our results place an empirical constraint on this interception scenario. If embedded planets are common in our sample, suffer negligible local extinction, and have H$\alpha$ emission that traces their accretion as predicted by accretion models \citep{2025AJ....169...35C,2019ApJ...885...94T,2012A&A...548A..56R,1998ApJ...492..323G}, planets with accretion ratios of $E\gtrsim1$ would generally have been detected in our survey. Under the same assumptions, an embedded planet would generally need an accretion ratio of $E\lesssim0.01$ to remain undetected. 


\section{Conclusions}



We have presented a uniform search for H$\alpha$-emitting accreting protoplanets in archival VLT/MUSE observations of 60 protoplanetary disks. Our main results are:

\begin{enumerate}


\item More than 85\% of the targets show resolved millimeter-continuum substructures (Figure~\ref{fig:alma_disk_gallery}). Our reduction and candidate-selection procedure recovers all previously known companions within the adopted search region, including the accreting protoplanets PDS~70~b and c, but identifies only one new H$\alpha$ companion candidate, CC1, around HD~34282. This low yield highlights the apparent rarity of directly detectable H$\alpha$-bright protoplanets in structurally rich disks.

\item CC1 is detected at an SNR of 5.3 and a projected separation of $70.2\pm7.7$~au (\S\ref{sec:res}; Figure~\ref{fig:HD34282}). Its distinct H$\alpha$ emission, together with spatially coincident structures in archival SPHERE and NACO observations and its consistency with a planet inferred from the millimeter-continuum morphology, makes it a compelling protoplanet candidate and an important target for follow-up.

\item Twenty observations are sensitive to planets no fainter in H$\alpha$ than WISPIT~2b throughout projected separations of 40--100\,au (\S\ref{sec:res}; Figure~\ref{fig:contrast_curve}). No such planet is detected in this sensitivity-selected subsample, yielding a one-sided 95\% upper limit of 14\% on the fraction of disks hosting at least one such planet, or fewer than about one in seven disks. By contrast, only six and two observations reach the H$\alpha$ luminosities of PDS~70~b and c, respectively, throughout the same interval, leaving the occurrence of these fainter accreting planets poorly constrained.

\item H$\alpha$ non-detections do not necessarily imply the absence of forming giant planets (Figure~\ref{fig:four_cases}). A giant planet may be absent, present but not actively accreting at the time of observation, or actively accreting while remaining undetectable because its intrinsic H$\alpha$ emission is weak or strongly attenuated. 

\item Our H$\alpha$ limits also constrain the extent to which embedded planets can intercept disk accretion flows (Figure~\ref{fig:stellar_macc_hist_with_planet_upper_limits}). For a fiducial PDS~70~c-like planet, the inferred planetary accretion-rate upper limits are typically at least two orders of magnitude below the measured stellar accretion rates. If embedded planets are common, suffer negligible local extinction, and produce H$\alpha$ emission according to the adopted accretion relations, planets with planet-to-star accretion ratios of $E\gtrsim1$ would generally have been detected, whereas an embedded planet would generally require $E\lesssim0.01$ to remain undetected.

\end{enumerate}

As new dedicated H$\alpha$ instruments such as MagAO-X \citep{2025AJ....169...35C} expand the accessible parameter space, this archival MUSE census provides a statistical benchmark for future surveys, both for protoplanet demographics and for constraints on planetary accretion. Improved understanding of accretion variability, intrinsic H$\alpha$ emission, and local extinction will further clarify the population of forming planets that remains hidden from current searches, and help connect the demographics of accreting protoplanets to those of more evolved giant planets.

\begin{acknowledgments}
We thank the anonymous referee for providing thoughtful
and constructive questions and suggestions. Z.L. thanks Sean M. Andrews, Pietro Curone, Jane Huang, Feng Long, Richard Teague, Ke Zhang, and their collaborators for publicly releasing the ALMA continuum images used in this work. We thank Giacomo Beccari, Henri Boffin, Lodovico Coccato, Danuta Dobrzycka, Carlo Felice Manara, John Pritchard, and Paula Sanchez Saez of the ESO Helpdesk for advice on VLT/MUSE data reduction, and Jaehan Bae, Fuyan Bian, Simon Casassus, Kan Chen, Lucas Cieza, Gabriele Cugno, Thayne Currie, Ming Fang, Antonio Garufi, Gregory J. Herczeg, Sebastián Jorquera, Jinlin Li, Xiaoyi Ma, Gabriel-Dominique Marleau, Camryn Mullin, Nagayoshi Ohashi, James Owen, Laura Pérez, Bin B. Ren, Alessandro Ruzza, Taichi Uyama, Miguel Vioque, Jason Wang, Emma Whelan, Yifan Zhou, and Zhaohuan Zhu for helpful discussions about this work. Z.L. and R.D. were supported by the National Natural Science Foundation of China (Grant No. 12621002). H.J. acknowledges support from the German Aerospace Center (DLR) and the Federal Ministry for Economic Affairs and Energy (BMWi) through program 50OR2513 ‘RAP’. M.T. is supported by JSPS KAKENHI grant No. 24H00242. M.B. has received funding from the European Research Council (ERC) under the European Union's Horizon 2020 research and innovation programme (PROTOPLANETS, grant agreement No. 101002188). Y.H. was supported by the Jet Propulsion Laboratory, California Institute of Technology, under a contract with the National Aeronautics and Space Administration (80NM0018D0004) and from program \#HST-GO-17427 that was provided by NASA through a grant from the Space Telescope Science Institute, which is operated by the Association of Universities for Research in Astronomy, Inc., under NASA contract NAS 5-26555. C.C. acknowledges support by ANID BASAL project FB210003. This research was enabled in part by support provided by the Digital Research Alliance of Canada (\url{https://alliancecan.ca/en}), and by the High-performance Computing Platform of Peking University. This study is based on observations collected at the European Organisation for Astronomical Research in the Southern Hemisphere under ESO program IDs listed in Table~\ref{tab:obs_log}. 
This paper makes use of the following ALMA data:
ADS/JAO.ALMA\#2012.1.00350.S,\\
ADS/JAO.ALMA\#2012.1.00761.S,\\
ADS/JAO.ALMA\#2013.1.00114.S,\\
ADS/JAO.ALMA\#2013.1.00708.S,\\
ADS/JAO.ALMA\#2015.1.00979.S,\\
ADS/JAO.ALMA\#2015.1.01301.S,\\
ADS/JAO.ALMA\#2016.1.00344.S,\\
ADS/JAO.ALMA\#2016.1.00484.L,\\
ADS/JAO.ALMA\#2016.1.00826.S,\\
ADS/JAO.ALMA\#2016.1.01164.S,\\
ADS/JAO.ALMA\#2017.1.00969.S,\\
ADS/JAO.ALMA\#2017.1.01419.S,\\
ADS/JAO.ALMA\#2017.1.01460.S,\\
ADS/JAO.ALMA\#2017.1.01678.S,\\
ADS/JAO.ALMA\#2018.1.00028.S,\\
ADS/JAO.ALMA\#2018.1.00532.S,\\
ADS/JAO.ALMA\#2018.1.00689.S,\\
ADS/JAO.ALMA\#2018.1.01309.S,\\
ADS/JAO.ALMA\#2018.A.00030.S,\\
ADS/JAO.ALMA\#2019.1.00738.S,\\
ADS/JAO.ALMA\#2019.1.01739.S,\\
ADS/JAO.ALMA\#2021.1.00128.L,\\
ADS/JAO.ALMA\#2021.1.01123.L,\\
ADS/JAO.ALMA\#2021.1.01205.S,\\
ADS/JAO.ALMA\#2022.1.00315.S,\\
ADS/JAO.ALMA\#2022.1.00760.S,\\
ADS/JAO.ALMA\#2022.1.00875.L,\\
ADS/JAO.ALMA\#2022.1.01302.S,\\
ADS/JAO.ALMA\#2023.1.00108.S,\\
ADS/JAO.ALMA\#2023.1.01379.S,\\
ADS/JAO.ALMA\#2024.1.01001.L.\\
ALMA is a partnership of ESO (representing its member states), NSF (USA) and NINS (Japan), together with NRC (Canada), NSTC and ASIAA (Taiwan), and KASI (Republic of Korea), in cooperation with the Republic of Chile. The Joint ALMA Observatory is operated by ESO, AUI/NRAO and NAOJ.
\end{acknowledgments}

%
\facilities{VLT/MUSE, VLT/SPHERE, VLT/NACO, ALMA}

\software{astropy \citep{2013A&A...558A..33A,2018AJ....156..123A,2022ApJ...935..167A}, NumPy \citep{NumPy}, Matplotlib \citep{Matplotlib}, SciPy \citep{2020SciPy-NMeth}.   }


\appendix

\counterwithin{figure}{section}
\renewcommand{\thefigure}{\thesection\arabic{figure}}

\section{Additional Figures}\label{sec:addfigures}

\begin{figure}[htbp]
    \centering
    \includegraphics[width=0.6\textwidth]
    {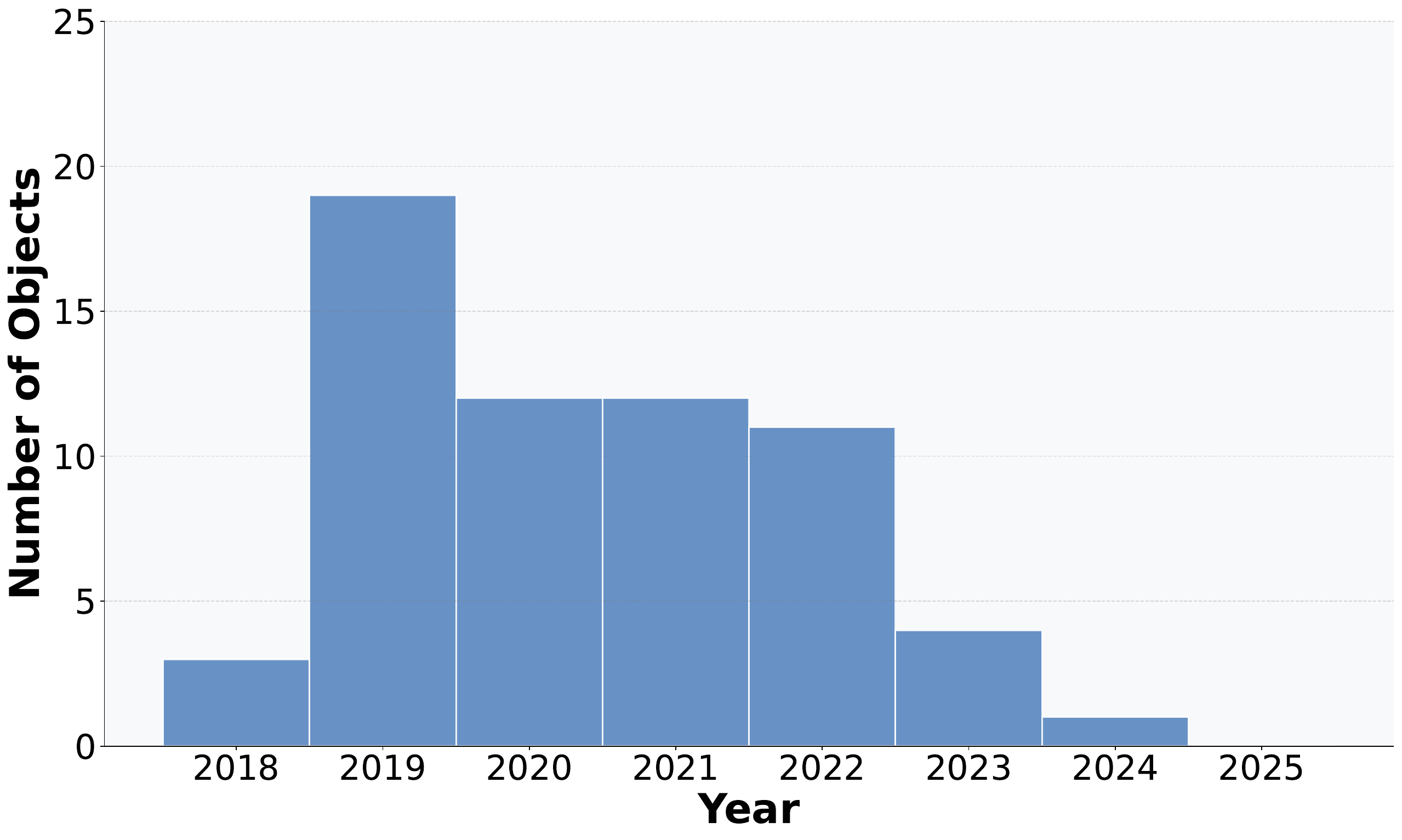}
    \caption{
    Distribution of MUSE observation years for our sample.
    }
    \label{fig:obs_year_hist}
\end{figure}

\begin{figure}[tbhp]
\centering
\includegraphics[width=1\linewidth]{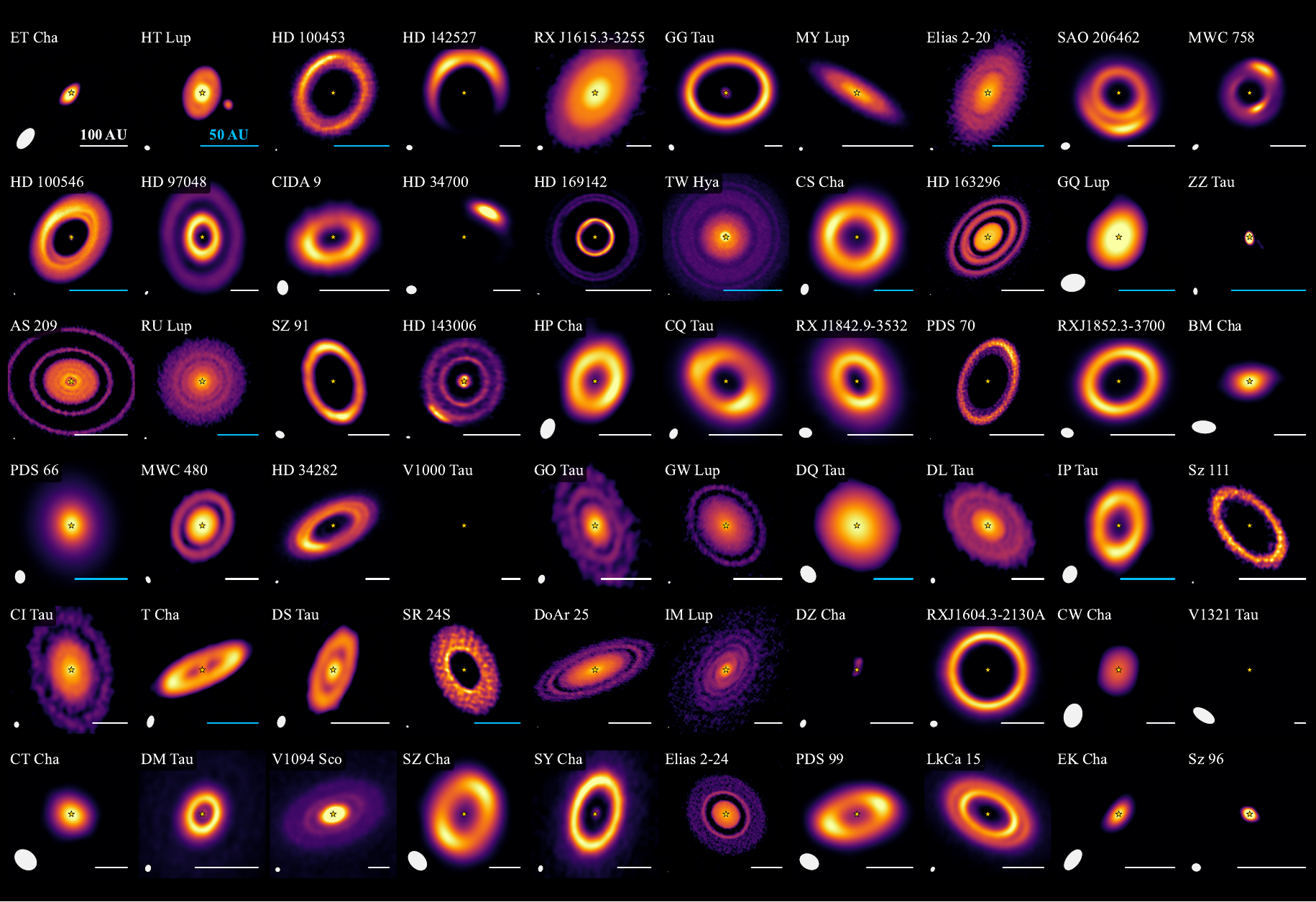}
\caption{ALMA dust-continuum images of the target sample. Images are available for 59 of the 60 targets; no corresponding ALMA image was found for V1000~Tau. Published images were adopted for RX~J1615.3$-$3255, SAO~206462, MWC~758, CQ~Tau, RX~J1842.9$-$3532, RX~J1852.3$-$3700, PDS~66, RX~J1604.3$-$2130A, DM~Tau, SY~Cha, and LkCa~15 \citep{2025ApJ...984L...6T,2025ApJ...984L...9C}; HT~Lup, MY~Lup, Elias~2$-$20, HD~163296, AS~209, RU~Lup, HD~143006, GW~Lup, DoAr~25, IM~Lup, and Elias~2$-$24 \citep{2018ApJ...869L..41A}; V1094~Sco \citep{2025ApJ...989....1Z}; CIDA~9, MWC~480, GO~Tau, DQ~Tau, DL~Tau, IP~Tau, CI~Tau, and DS~Tau \citep{2018ApJ...869...17L,2019ApJ...882...49L}; HD~34282 \citep{2026ApJ..1001..124M}; and TW~Hya \citep{2018ApJ...852..122H}. All remaining images were retrieved from the ALMA Science Archive. Gold stars mark stellar positions, and the synthesized beam is shown in the lower-left corner of each panel. Scale bars denote 100~au in white or 50~au in cyan. At least 85\% of the targets host substructures, including cavities, rings, and asymmetries.}
\label{fig:alma_disk_gallery}
\end{figure}

\begin{figure}[tbhp]
\centering
\includegraphics[width=1\linewidth]{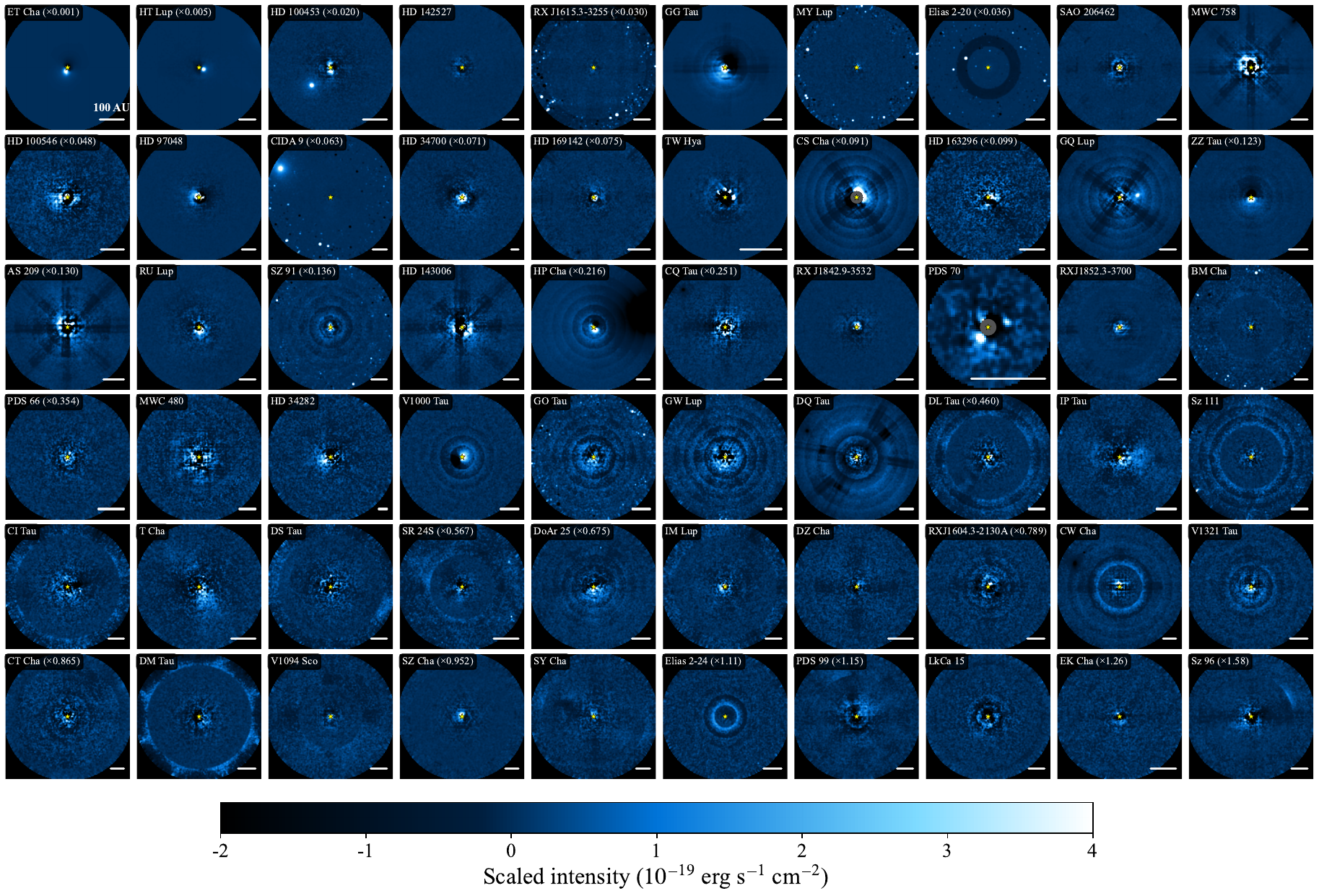}
\caption{MUSE H$\alpha$ flux gallery showing the final starlight-subtracted images for the 60 targets in our sample. Each image was constructed by averaging three spectral channels centered on H$\alpha$ (6561.50, 6562.75, and 6564.00\,$\mathrm{\AA}$). To reduce high-frequency noise, we smoothed the images with a Gaussian kernel with a FWHM of 2 pixels (50\,mas, corresponding to $\sim$70\% of the median PSF FWHM of 70\,mas). In each panel, the central yellow star marks the stellar position, and the white scale bar corresponds to 100\,au. All panels except PDS~70 display a field of view with a radius of $2.5^{\prime\prime}$. The PDS~70 panel is shown with a smaller field of view (radius of $0.75^{\prime\prime}$) to make the known planetary H$\alpha$ emission more visible. The color bar gives the scaled intensity in units of $10^{-19}$\,erg~s$^{-1}$~cm$^{-2}$; for some systems, the flux has been multiplied by the factor labeled in the upper-left corner to fit the common color scale. The underlying data are available on\dataset[Figshare]{https://doi.org/10.6084/m9.figshare.35107117}.}
\label{fig:flux_gallery}
\end{figure}

\section{Why PDS~70 Presents Highly Favorable Conditions}\label{sec:PDS70}

To understand why most MUSE observations do not reach the sensitivity achieved for PDS~70, we examine the main factors affecting H$\alpha$ detectability.
Although longer integration times should in principle improve the SNR, approximately 80\% of our observations have integration times comparable to or longer than that of PDS~70. Exposure time alone therefore cannot explain the systematically shallower limits in the archival sample. Instead, target distance and stellar luminosity near H$\alpha$ are likely to play central roles.

\begin{figure}[ht!]
\centering
\includegraphics[width=0.65\linewidth]{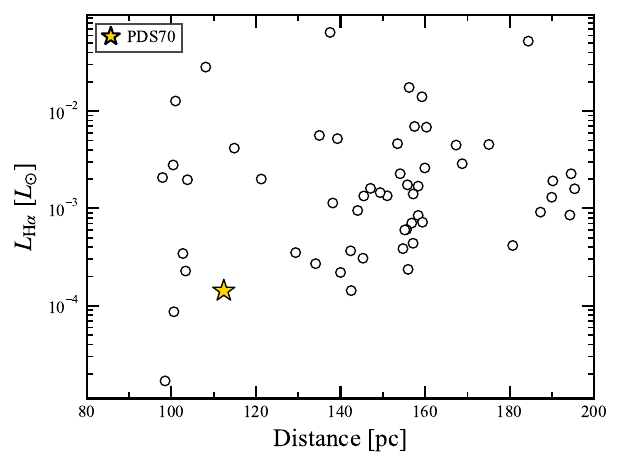}
\caption{Extinction-corrected stellar luminosity near H$\alpha$ versus distance for the survey sample. The luminosity is measured from the three wavelength channels centered on H$\alpha$ and includes both continuum and line emission. The gold star represents PDS~70.}
\label{fig:stellar_ha_lum_dist}
\end{figure}

Here, stellar luminosity near H$\alpha$ refers to the stellar luminosity measured from the three wavelength channels centered on H$\alpha$, including both nearby continuum emission and H$\alpha$ line emission. A lower stellar luminosity near H$\alpha$ leaves less stellar light to subtract, thereby improving the planet-to-star contrast and making an accreting planet easier to detect at a given instrumental contrast limit. Closer systems also improve detectability by increasing both the apparent planet flux and the angular separation from the star. Figure~\ref{fig:stellar_ha_lum_dist} shows the sample distribution in the extinction-corrected stellar luminosity--distance plane. PDS~70 stands out as both one of the closest systems in the sample and one with weak stellar emission near H$\alpha$.

In addition to these physical factors, MUSE-specific instrumental effects can also limit the achievable sensitivity \citep{2020A&A...644A.149X}. Spatial variations in the MUSE line-spread function can cause the stellar H$\alpha$ line profile to vary across the field of view. This variation produces mismatches between the reference H$\alpha$ profile and the local profile at individual spaxels, degrading the subtraction performance of MHRSDI. This effect is more severe for sources with brighter stellar H$\alpha$ line emission, which leaves stronger residuals after subtraction. Strong H$\alpha$ line emission is generally associated with ongoing gas accretion in young stars \citep{2016ARA&A..54..135H,2009A&A...504..461F}. PDS~70 has one of the lowest measured accretion rates in our sample, suggesting relatively weak stellar H$\alpha$ line emission and therefore milder instrumental residuals.

Overall, most archival MUSE observations lack the sensitivity to detect PDS~70~b and c at their respective separations. PDS~70 presents highly favorable conditions because it combines a small distance with little stellar light near H$\alpha$, yielding a highly favorable planet-to-star contrast.


\startlongtable
\begin{deluxetable*}{ccccccc} 

\tablecaption{MUSE Observation Log\label{tab:obs_log}}
\tablewidth{\textwidth}
\tabletypesize{\normalsize}
\setlength{\tabcolsep}{3pt}
\renewcommand{\arraystretch}{1.08}

\tablehead{
\colhead{Name} &
\colhead{Program ID} &
\colhead{Date} &
\colhead{$T_{\mathrm{int}},\,N_{\mathrm{frame}}$} &
\colhead{FWHM} &
\colhead{Ap. corr.} &
\colhead{EE} \\
\colhead{} &
\colhead{} &
\colhead{} &
\colhead{} &
\colhead{(mas)} &
\colhead{} &
\colhead{(\%)}}
\colnumbers
\startdata
AS 209 & 106.21EN.001 & 2022 Jul 1 & 300\,s,\,7 & 55.2 & 12.3 & 13.6\% \\
BM Cha & 109.231G.002 & 2022 Jun 30 & 300\,s,\,3 & 70.2 & 8.8 & 11.4\% \\
CIDA 9 & 0104.C-0919(A) & 2019 Nov 2 & 300\,s,\,6 & 93.0 & 12.6 & 5.2\% \\
CI Tau & 0104.C-0919(B) & 2019 Nov 6 & 300\,s,\,6 & 162.2 & 7.0 & 4.7\% \\
CQ Tau & 106.20YJ.001 & 2021 Feb 13--24 & 130\,s,\,24 & 71.8 & 12.9 & 7.7\% \\
CS Cha & 0103.C-0524(A) & 2019 Apr 19 & 242\,s,\,8 & 119.8 & 6.3 & 7.3\% \\
CT Cha & 0103.C-0524(A) & 2019 Apr 20 & 242\,s,\,8 & 167.5 & 5.8 & 4.6\% \\
CW Cha & 109.231G.002 & 2023 Jan 13--23 & 650\,s,\,6 & 142.0 & 6.5 & 5.6\% \\
DL Tau & 0104.C-0919(B) & 2019 Dec 6 & 300\,s,\,6 & 75.5 & 9.5 & 10.6\% \\
DM Tau & 108.22DZ.004 & 2021 Oct 29 & 270\,s,\,40 & 88.5 & 7.6 & 8.8\% \\
DoAr 25 & 108.22DZ.009 & 2022 Sep 20--21 & 270\,s,\,12 & 148.2 & 9.0 & 4.3\% \\
DQ Tau & 114.27MG.002 & 2024 Oct 13--Nov 22 & 630\,s,\,8; 634\,s,\,4 & 52.8 & 10.4 & 16.1\% \\
DS Tau & 0104.C-0919(B) & 2019 Nov 2 & 300\,s,\,6 & 245.8 & 5.4 & 2.8\% \\
DZ Cha & 0104.C-0538(A) & 2020 Feb 8--29 & 167\,s,\,24 & 83.0 & 10.7 & 9.3\% \\
EK Cha & 108.22DZ.002 & 2022 Jan 8 & 350\,s,\,25 & 72.0 & 8.6 & 11.6\% \\
Elias 2-20 & 0104.C-0919(A) & 2021 Jul 5 & 300\,s,\,6 & 59.0 & 20.4 & 9.3\% \\
Elias 2-24 & 106.21EN.001 & 2021 Jul 2--Aug 23 & 300\,s,\,16 & 43.5 & 9.2 & 16.3\% \\
ET Cha\textsuperscript{b} & 108.22DZ.003 & 2022 Nov 21--Dec 21 & 345\,s,\,18; 360\,s,\,15 & 70.0 & 9.8 & 9.8\% \\
GG Tau\textsuperscript{b} & 106.21EP.001 & 2021 Feb 6--10 & 358\,s,\,8 & 70.0 & 9.8 & 9.8\% \\
GO Tau & 0104.C-0919(A) & 2019 Nov 3 & 300\,s,\,6 & 172.8 & 6.8 & 3.9\% \\
GQ Lup & 0103.C-0524(A) & 2019 Apr 20 & 139\,s,\,12 & 62.5 & 11.4 & 14.3\% \\
GW Lup & 0104.C-0919(A) & 2020 Mar 17 & 300\,s,\,6 & 48.0 & 10.5 & 16.3\% \\
HD 100453 & 0104.C-0449(A) & 2020 Feb 2 & 300\,s,\,6 & 41.2 & 10.9 & 14.1\% \\
HD 100546 & 0103.C-0399(A) & 2019 Apr 14--29 & 4\,s,\,80 & 70.0 & 9.7 & 10.4\% \\
HD 142527 & 0103.C-0399(A) & 2019 Apr 28 & 24\,s,\,40 & 58.0 & 22.8 & 7.7\% \\
HD 143006 & 106.21EN.001 & 2022 May 25--Jul 1 & 100\,s,\,12 & 69.2 & 6.8 & 14.7\% \\
HD 163296 & 0103.C-0399(A) & 2019 Apr 29 & 250\,s,\,2 & 58.8 & 8.3 & 22.3\% \\
HD 169142 & 0103.C-0399(A) & 2019 Apr 28 & 28\,s,\,40 & 52.8 & 14.9 & 11.2\% \\
HD 34282 & 0104.C-0449(A) & 2019 Nov 13 & 80\,s,\,24 & 67.0 & 6.8 & 14.6\% \\
HD 34700 & 0104.C-0449(A) & 2019 Dec 29 & 48\,s,\,24 & 47.0 & 16.9 & 9.8\% \\
HD 97048 & 2102.C-5050(B) & 2019 Apr 14--15 & 60\,s,\,60 & 117.3 & 6.6 & 7.1\% \\
HP Cha & 108.22DZ.006 & 2023 Jan 16--28 & 270\,s,\,24; 315\,s,\,6 & 103.5 & 9.8 & 6.6\% \\
HT Lup\textsuperscript{b} & 106.21EN.001 & 2021 Jul 22 & 90\,s,\,17 & 70.0 & 9.8 & 9.8\% \\
IM Lup & 0104.C-0919(A) & 2020 Mar 17 & 300\,s,\,6 & 59.0 & 9.3 & 19.3\% \\
IP Tau & 0104.C-0919(B) & 2020 Jan 1 & 300\,s,\,6 & 90.2 & 11.1 & 6.0\% \\
LkCa 15 & 0103.C-0486(I) & 2019 Sep 29 & 250\,s,\,32 & 62.5 & 6.5 & 15.5\% \\
MWC 480 & 110.245G.001 & 2022 Dec 1--25 & 20\,s,\,105 & 154.5 & 7.3 & 4.8\% \\
MWC 758\textsuperscript{a} & 105.2063.001 & 2020 Dec 24 & 269\,s,\,8 & 70.0 & 9.8 & 9.8\% \\
MY Lup & 60.A-9482(A) & 2018 Sep 8 & 30\,s,\,16 & 36.8 & 6.6 & 22.7\% \\
PDS 66 & 108.22DZ.001 & 2023 Apr 21 & 70\,s,\,16 & 190.5 & 5.5 & 4.3\% \\
PDS 70 & 60.A-9100(K) & 2018 Jun 20 & 300\,s,\,6 & 48.8 & 13.9 & 12.3\% \\
PDS 99 & 108.22DZ.009 & 2022 Sep 21 & 270\,s,\,33 & 117.5 & 9.2 & 5.4\% \\
RU Lup & 106.21EN.001 & 2021 Jul 2 & 80\,s,\,32 & 52.5 & 7.2 & 24.7\% \\
RX J1604.3-2130A & 0104.C-0919(B) & 2021 Jul 4 & 300\,s,\,6 & 57.8 & 11.4 & 14.4\% \\
RX J1615.3-3255 & 60.A-9482(A) & 2018 Sep 6 & 30\,s,\,16 & 42.5 & 13.6 & 12.5\% \\
RX J1842.9-3532 & 109.23A6.011 & 2022 Aug 27--28 & 180\,s,\,43 & 53.5 & 10.6 & 16.9\% \\
RX J1852.3-3700 & 109.23A6.012 & 2022 Aug 27--28 & 180\,s,\,18; 150\,s,\,10 & 50.0 & 8.4 & 20.9\% \\
SAO 206462 & 0103.C-0399(A) & 2019 Apr 29 & 32\,s,\,35 & 44.0 & 12.5 & 13.1\% \\
SR 24S & 0104.C-0919(A) & 2021 Aug 30 & 300\,s,\,6 & 76.0 & 16.6 & 6.0\% \\
SY Cha & 0104.C-0931(B) & 2020 Feb 4--Mar 4 & 301\,s,\,16 & 109.2 & 12.1 & 5.4\% \\
Sz 111 & 0104.C-0919(A) & 2021 Apr 23 & 300\,s,\,6 & 42.2 & 7.0 & 24.2\% \\
Sz 91 & 0104.C-0919(A) & 2021 Mar 9 & 300\,s,\,6 & 59.5 & 23.3 & 8.4\% \\
Sz 96 & 109.231G.001 & 2023 May 2--Jun 16 & 676\,s,\,9 & 59.0 & 14.8 & 11.3\% \\
SZ Cha & 108.22DZ.005 & 2022 Dec 21--2023 Jan 27 & 345\,s,\,33 & 110.5 & 11.3 & 5.7\% \\
T Cha & 108.22DZ.007 & 2023 Jun 15 & 240\,s,\,8 & 93.5 & 12.5 & 5.3\% \\
TW Hya\textsuperscript{a} & 0104.C-0449(A) & 2020 Jan 13 & 160\,s,\,16 & 70.0 & 9.8 & 9.8\% \\
V1000 Tau\textsuperscript{b} & 0104.C-0624(B) & 2020 Feb 7 & 275\,s,\,8 & 70.0 & 9.8 & 9.8\% \\
V1094 Sco & 0103.C-0399(A) & 2019 Apr 14--Jun 19 & 300\,s,\,16 & 122.5 & 11.2 & 4.3\% \\
V1321 Tau & 0104.C-0624(B) & 2019 Dec 8--2020 Jan 10 & 275\,s,\,16 & 93.0 & 12.5 & 5.4\% \\
ZZ Tau\textsuperscript{b} & 0104.C-0624(A) & 2020 Jan 14 & 275\,s,\,8 & 70.0 & 9.8 & 9.8\% \\
\enddata

\tablecomments{Targets in our MUSE sample.
(1) Target name.
(2) MUSE program ID.
(3) Observation date.
(4) \(T_{\rm int}\): integration time per frame, and \(N_{\rm frame}\): number of frames.
(5) Full width at half maximum (FWHM) of stellar PSF measured from a Moffat profile, in mas.
(6) Aperture-correction factor, defined as the ratio of the total stellar flux measured within a circular aperture of radius 70 pixels to the flux measured within a square aperture whose side length is the stellar FWHM.
(7) Ensquared Energy (EE), defined as the fraction of the total energy contained within a $3\times3$ pixel box (75\,mas $\times$75\,mas), characterizing the concentration of the source light in the core. 
\textsuperscript{a}Sources saturated near the image centroid in both H$\alpha$ and the nearby continuum, for which median values for FWHM, Aperture-correction factor and EE are adopted. 
\textsuperscript{b}Close binaries for which these parameters are also adopted.
}

\end{deluxetable*}

\startlongtable

\begin{deluxetable*}{cccccc}
\tablecaption{Target Information\label{tab:target_info}}
\tablewidth{\textwidth}
\tabletypesize{\normalsize}
\setlength{\tabcolsep}{13pt}
\tablehead{
\colhead{Name} &
\colhead{Distance} &
\colhead{$A_V$} &
\colhead{$M_\ast$} &
\colhead{$\log \dot{M}_{\rm acc}$} &
\colhead{Ref.} \\
\colhead{} &
\colhead{(pc)} &
\colhead{(mag)} &
\colhead{($M_\odot$)} &
\colhead{($M_\odot\,{\rm yr}^{-1}$)} &
\colhead{}
}
\colnumbers
\startdata
AS 209 & 121.2 & 0.8 & 0.50 & $-8.10$ & 1, 2, 2, 2 \\
BM Cha & 194.5 & 3.1 & 0.98 & $-8.09$ & 1, 3, 3, 3 \\
CIDA 9 & 175.1 & 7.0 & 0.66 & $-8.74$ & 1, 4, 5, 5 \\
CI Tau & 160.3 & 1.9 & 1.00 & $-7.30$ & 1, 2, 2, 2 \\
CQ Tau & 149.4 & 0.4 & 1.40 & $-8.40$ & 1, 2, 2, 2 \\
CS Cha & 168.8 & 0.6 & 0.90 & $-8.00$ & 1, 2, 2, 2 \\
CT Cha & 190.0 & 0.8 & 0.90 & $-6.50$ & 1, 2, 2, 2 \\
CW Cha & 194.2 & 2.1 & 0.75 & $-8.13$ & 1, 3, 3, 3 \\
DL Tau & 159.9 & 1.3 & 0.60 & $-7.20$ & 1, 2, 2, 2 \\
DM Tau & 144.0 & 0.0 & 0.40 & $-7.90$ & 1, 2, 2, 2 \\
DoAr 25 & 138.2 & 2.9 & 0.90 & $-8.94$ & 1, 2, 2, 6 \\
DQ Tau & 195.4 & 0.4 & 0.40 & $-7.70$ & 1, 2, 2, 2 \\
DS Tau & 158.4 & 1.0 & 0.50 & $-8.60$ & 1, 2, 2, 2 \\
DZ Cha & 100.6 & 0.0 & 0.40 & $<-10.10$ & 1, 2, 2, 7 \\
EK Cha & 98.5 & 0.0 & 0.15 & $-9.89$ & 1, 8, 8, 8 \\
Elias 2-20 & 137.5 & 14.0 & 0.50 & $-6.90$ & 1, 9, 9, 9 \\
Elias 2-24 & 139.3 & 8.7 & 0.80 & $-6.40$ & 1, 9, 9, 9 \\
ET Cha & 103.4 & 0.0 & 0.50 & $-9.50$ & 1, 2, 2, 2 \\
GG Tau & 145.5 & 0.3 & 0.50 & $-7.80$ & 2, 2, 2, 2 \\
GO Tau & 142.4 & 1.2 & 0.60 & $-7.93$ & 1, 10, 10, 10 \\
GQ Lup & 154.1 & 0.6 & 0.60 & $-7.80$ & 1, 2, 2, 2 \\
GW Lup & 155.2 & 0.8 & 0.40 & $-8.90$ & 1, 2, 2, 2 \\
HD 100453 & 103.8 & 0.0 & 1.60 & $<-8.30$ & 1, 2, 2, 4 \\
HD 100546 & 108.1 & 0.1 & 2.20 & $-7.00$ & 1, 2, 2, 2 \\
HD 142527 & 159.3 & 0.6 & 2.00 & $-7.40$ & 1, 2, 2, 2 \\
HD 143006 & 167.3 & 0.7 & 1.40 & $-7.71$ & 1, 2, 2, 11 \\
HD 163296 & 101.0 & 0.0 & 2.00 & $-7.50$ & 1, 2, 2, 2 \\
HD 169142 & 114.9 & 0.0 & 1.60 & $-8.70$ & 1, 2, 2, 4 \\
HD 34282 & 308.6 & 0.6 & 1.90 & $-7.70$ & 1, 12, 12, 2 \\
HD 34700 & 350.5 & 0.0 & 2.00 & $<-8.30$ & 1, 2, 2, 13 \\
HD 97048 & 184.4 & 1.1 & 2.60 & $<-8.16$ & 1, 2, 2, 4 \\
HP Cha & 187.3 & 1.6 & 1.70 & $-8.97$ & 2, 2, 2, 4 \\
HT Lup & 153.5 & 1.4 & 1.50 & $-8.12$ & 1, 2, 2, 11 \\
IM Lup & 155.8 & 1.0 & 0.80 & $-7.85$ & 1, 2, 2, 11 \\
IP Tau & 129.4 & 0.7 & 0.60 & $-9.10$ & 1, 2, 2, 2 \\
LkCa 15 & 157.2 & 1.0 & 1.20 & $-7.90$ & 1, 2, 2, 2 \\
MWC 480 & 156.2 & 0.2 & 2.10 & $-7.60$ & 1, 2, 2, 2 \\
MWC 758 & 155.9 & 0.2 & 1.70 & $-7.35$ & 1, 2, 2, 4 \\
MY Lup & 157.2 & 0.8 & 1.30 & $-8.00$ & 1, 2, 2, 2 \\
PDS 66 & 97.9 & 0.0 & 1.20 & $-8.40$ & 1, 2, 2, 2 \\
PDS 70 & 112.4 & 0.0 & 0.90 & $-9.89$ & 1, 2, 2, 14 \\
PDS 99 & 156.8 & 1.2 & 0.90 & -- & 1, 2, 2 \\
RU Lup & 157.5 & 0.0 & 0.60 & $-7.60$ & 1, 2, 2, 2 \\
RX J1604.3-2130A & 145.3 & 0.6 & 1.00 & $-10.48$ & 1, 2, 2, 11 \\
RX J1615.3-3255 & 155.6 & 0.0 & 0.70 & $-8.70$ & 1, 2, 2, 2 \\
RX J1842.9-3532 & 151.0 & 1.1 & 1.20 & $-8.60$ & 1, 2, 2, 2 \\
RX J1852.3-3700 & 147.1 & 0.8 & 1.10 & $-8.80$ & 1, 2, 2, 2 \\
SAO 206462 & 135.0 & 0.4 & 1.60 & $-7.40$ & 1, 2, 2, 2 \\
SR 24S & 100.4 & 5.0 & 0.80 & $-10.20$ & 1, 2, 2, 2 \\
SY Cha & 180.7 & 0.6 & 0.70 & $-8.90$ & 1, 2, 2, 2 \\
Sz 111 & 158.4 & 1.1 & 0.50 & $-9.40$ & 1, 2, 2, 2 \\
Sz 91 & 159.4 & 1.9 & 0.50 & $-9.10$ & 1, 2, 2, 2 \\
Sz 96 & 156.0 & 0.8 & 0.46 & $-9.39$ & 1, 11, 11, 11 \\
SZ Cha & 190.2 & 1.5 & 1.50 & $-7.60$ & 1, 2, 2, 2 \\
T Cha & 102.7 & 1.2 & 1.10 & $-8.40$ & 1, 2, 2, 4 \\
TW Hya & 60.1 & 0.0 & 0.70 & $-8.90$ & 1, 2, 2, 4 \\
V1000 Tau & 140.0 & 2.6 & 0.66 & -- & 1, 15, 16 \\
V1094 Sco & 154.8 & 1.0 & 0.90 & $-7.90$ & 1, 2, 2, 2 \\
V1321 Tau & 142.5 & 0.7 & 0.70 & -- & 1, 10, 10 \\
ZZ Tau & 134.1 & 1.0 & 0.70 & $-9.16$ & 1, 10, 10, 17 \\
\enddata
\tablecomments{
{References order: distance, $A_V$, $M_\ast$,
and $\log\dot{M}_{\rm acc}$}. {\bf Refs.}
(1) \citet{Gaia};
(2) \citet{Garufi2026};
(3) \citet{Nisini2018};
(4) \citet{2020ApJ...892..111F};
(5) \citet{Rota2025};
(6) \citet{2018ApJ...869L..41A};
(7) \citet{Canovas2018};
(8) \citet{Rugel2018};
(9) \citet{2021MNRAS.501.2934C};
(10) \citet{2020PASJ...72...80Y};
(11) \citet{2023ASPC..534..539M};
(12) \citet{Asensio2021};
(13) \citet{Mendigut2011};
(14) \citet{2020ApJ...892...81T};
(15) \citet{2014ApJ...786...97H};
(16) \citet{2018ApJ...859...33G};
(17) \citet{2022MNRAS.515..796B};
For sources with missing accretion rates, no corresponding accretion-rate reference is listed.}
\end{deluxetable*}




\bibliography{sample701}{}
\bibliographystyle{aasjournalv7}



\end{document}